\documentclass[11pt]{article}

\usepackage[letterpaper, text={6.5in, 9.0in}]{geometry}
\usepackage{amsmath}
\usepackage{amsthm}
\usepackage{amssymb}
\usepackage{stmaryrd}
\usepackage{natbib}
\usepackage{xcolor}
\usepackage{graphicx} 
\usepackage{bm}
\usepackage{subcaption}
\usepackage{caption}
\usepackage{booktabs}
\usepackage{multirow}
\usepackage{float}
\usepackage{array}
\usepackage{cleveref}
\usepackage[table]{xcolor}
\usepackage{longtable}
\usepackage{makecell}

\newcommand{\est}[2]{%
  \makecell[c]{{\footnotesize #1}\\[-2pt]{\scriptsize #2}}%
}

\newcommand{\sigest}[2]{%
  \makecell[c]{%
    {\footnotesize\bfseries\boldmath #1}\\[-2pt]
    {\scriptsize\bfseries\boldmath #2}%
  }%
}

\newcommand{\indep}{\perp\!\!\!\perp}

\newtheorem{proposition}{Proposition}

\title{Bayesian Scalar-on-Tensor Regression via Predictor Envelope Models}
\author{
John Skarmeas and Peng Zeng\thanks{
Corresponding author: 
Peng Zeng, 
Department of Mathematics and Statistics, 
Auburn University, Auburn, AL 36849, USA. 
Email: zengpen@auburn.edu.} \\
Department of Mathematics and Statistics, Auburn University}

\begin{document}

\maketitle

\begin{abstract}
We propose a Bayesian framework for scalar-on-tensor regression based on tensor predictor envelope model (BSTREM). 
Rather than imposing a low-rank structure on the coefficient tensor alone, 
BSTREM exploits the relationship between the regression coefficients and the separable covariance structure of the tensor predictor to eliminate predictor variation that is immaterial to the response, 
thereby improving estimation efficiency. 
The model accommodates additional covariates and provides full posterior uncertainty quantification. 
To ensure identifiability, we derive the density, an unconstrained parameterization, and the corresponding Jacobian for positive definite matrices with their (1,1) entry fixed at one. 
These results facilitate the development of an efficient Metropolis-within-Gibbs sampler. 
Envelope dimensions are selected using BIC. 
Simulation studies demonstrate substantial gains in estimation accuracy and well-calibrated credible intervals when the envelope structure holds, 
at a computational cost considerably lower than that of a vectorized envelope model. 
An application to data from the Osteoarthritis Initiative further illustrates the proposed method.

\end{abstract}

\section{Introduction}
\label{section:introduction}

Tensor-valued data arise in many modern applications, including neuroimaging, chemometrics, spatiotemporal analysis, and image processing. A key challenge in analyzing tensor-valued data lies in their high dimensionality and complex multilinear structure. Simply vectorizing tensor-valued data can result in severe loss of structural information, dramatic increase in the number of parameters, and reduction in statistical efficiency.
\cite{kolda2009tensor} and \cite{auddy2025tensors} provide comprehensive reviews of the mathematical foundation and statistical models of tensor-valued data.

Scalar-on-tensor regression \citep{zhou2013tensor} considers regression problems with a scalar response and tensor-valued predictors, typically assuming a low-rank CP-decomposition to reduce the dimensionality of the predictors. This framework has been extended and generalized in various directions.
For example, 
\cite{li2018tucker} considered the more flexible Tucker decomposition; 
\cite{raskutti2019convex} developed a general convex-regularized framework; 
\cite{hao2021sparse} proposed a sparse tensor additive regression model; 
\cite{konyar2024federated} considered model fitting in a distributed setting while preserving data privacy; and 
\cite{konyar2025robust} developed a robust approach to accommodate potential outliers.
Bayesian inference for tensor regression has also received considerable attention; 
see, for example, 
\cite{guhaniyogi2017bayesian}, \cite{spencer2025bayesian}, and \cite{lyu2026bayesian}. 
Despite the dimension reduction achieved through low-rank decomposition, tensor-valued predictors can still be high-dimensional, motivating further dimension reduction techniques to improve computational and statistical efficiency.

The envelope model \citep{cook2010envelope} provides an effective dimension reduction framework that improves estimation efficiency by identifying a material subspace relevant to the regression while excluding variation in the remaining components that is immaterial to the regression. 
\cite{cook2013envelopes} and \cite{cook2015foundations} extended this framework to predictor envelopes, making it applicable to more general regression settings. 
For tensor-valued data, \cite{li2017parsimonious} and \cite{zhang2017tensor} generalized these ideas by proposing tensor response envelopes and tensor predictor envelopes, respectively. 
See \cite{zeng2026envelope} for a recent review of envelope models. 
Although most research on envelope models has focused on a frequentist perspective, Bayesian approaches have also been studied in the literature; 
see, for example, \cite{khare2017bayesian}, \cite{chakraborty2024comprehensive}, and \cite{Zeng2026rolem}.
It is worth noting that these Bayesian approaches focus exclusively on conventional vector-valued data and do not address tensor-valued data.

The CP-decomposition and envelope models represent two distinct dimension reduction techniques. The former assumes a low-rank structure for the tensor-valued coefficients, and its success depends on how well the original tensor can be approximated by this low-rank structure. In contrast, the envelope model jointly models the response and the predictors, linking the response mean to the covariance structure of the predictors. Its success lies in accurately distinguishing the material components from the immaterial components.

In this paper, we develop a Bayesian framework for scalar-on-tensor regression based on predictor envelope models, referred to as BSTREM. The main contributions of this work are as follows.
\begin{itemize}
\item 
BSTREM provides a novel dimension reduction approach for scalar-on-tensor regression and
can improve estimation efficiency compared with alternative approaches. 
\item 
BSTREM provides a principled framework for uncertainty quantification of model parameters and regression coefficients, in contrast to its frequentist counterpart.
\item 
We derive the density, parameterization, and Jacobian for positive definite matrices whose $(1, 1)$ entry is constrained to be one. These results facilitate posterior computation and efficient sampling in the proposed Bayesian framework and are also applicable to a broader class of statistical models involving such constrained positive definite matrices. 
\end{itemize}

The remainder of the paper is organized as follows.
Section~\ref{section:review} reviews relevant literature on tensor regression and envelope models. 
Section~\ref{section:model} introduces the proposed Bayesian inference framework. 
Section~\ref{section:pdm} derives the density, parameterization, and Jacobian for positive definite matrices whose $(1, 1)$ entry is constrained to be one.
Section~\ref{section:implementation} discusses computational and implementation details. 
To evaluate the performance of the proposed method, 
Section~\ref{section:examples} presents simulation studies and Section~\ref{sec:real-data} presents a real data analysis.
Section~\ref{section:conclusion} concludes the paper with a discussion of the results and potential future work. 
Proofs and detailed derivations are provided in the supplementary material.

\section{Literature Review}
\label{section:review}

This section first introduces the terminology and notation related to tensors; see \cite{kolda2009tensor} for further discussion. We then review the existing literature on tensor regression and envelope models. 

A tensor $X\in\mathbb{R}^{p_1\times \cdots\times p_D}$ is a multi-dimensional array with elements $x_{i_1, \ldots, i_D}$ \citep{kolda2009tensor}.  
A tensor $X$ is said to have rank one if it can be expressed as the outer product of $D$ vectors,  
$X = b^{(1)} \circ \cdots \circ b^{(D)}$, where $x_{i_1, \ldots, i_D} = b_{i_1}^{(1)}\cdots b_{i_D}^{(D)}$ for $1 \leq i_k \leq p_k$, $k = 1, \ldots, D$. 
The CP-decomposition factorizes a tensor into a sum of several rank-one tensors. 
The $k$-mode matrix product of a tensor $X$ with a matrix $U \in \mathbb{R}^{m \times p_k}$, denoted by  $X\times_k U$, is a tensor of size $p_1 \times \cdots\times p_{k-1}\times m \times p_{k+1}\times \cdots \times p_D$, whose $(i_1, \ldots, i_{k-1}, j, i_{k+1}, \ldots, i_D)$-th element is $\sum_{i_k=1}^{p_k} x_{i_1, \ldots, i_D}u_{j, i_k}$. The Tucker decomposition factorizes a tensor $X$ as $X = C\times_1 G_1 \times_2 \cdots \times_D G_D$, where $C\in\mathbb{R}^{r_1\times\cdots\times r_D}$ is the core tensor and $G_k\in\mathbb{R}^{p_k\times r_k}$ are factor matrices, which is denoted by $X = \llbracket C; G_1, \ldots, G_D \rrbracket$. 

\subsection{Scalar-on-tensor regression}
\label{subsection:tensor}

For iid observations $\{(y_i, X_i), y_i\in\mathbb{R}, X_i\in\mathbb{R}^{p_1\times \cdots\times p_D}, i = 1, \ldots, n\}$, a scalar-on-tensor regression model assumes 
\begin{align}
    y_i = \alpha + \langle B, X_i\rangle + \varepsilon_i, 
    \qquad i = 1, \ldots, n,
\label{eq:reg-model}
\end{align}
where 
$\alpha\in\mathbb{R}$ is the intercept, 
$B\in\mathbb{R}^{p_1\times \cdots\times p_D}$ is a tensor of regression coefficients,  
$\langle\cdot, \cdot\rangle$ denotes the inner-product between two tensors of the same sizes, 
and $\varepsilon_i \in \mathbb{R}$ is the random error.  
The tensor of regression coefficients $B$ has $\prod_{k=1}^D p_k$ unknown parameters. 
Thus, it is appealing to impose a structure on $B$ to reduce its dimensionality and improve estimation efficiency.

\cite{zhou2013tensor} assumes that $B$ can be represented as a rank-$R$ CP decomposition \citep{kolda2009tensor} as follows,
\begin{align*}
    B = \sum_{r=1}^R \beta_1^{(r)} \circ \beta_2^{(r)} \circ \cdots \circ \beta_D^{(r)}, 
\end{align*}
where $\beta_k^{(r)} \in \mathbb{R}^{p_k}$ for $k = 1, \ldots, D$ and $r = 1, \ldots, R$. 
This representation reduces the number of parameters in $B$ from $\prod_{k=1}^D p_k$ to $R\sum_{k=1}^D p_k$.
The same strategy has been adopted in many studies, for example, 
\cite{raskutti2019convex}, \cite{konyar2024federated}, \cite{konyar2025robust}, 
\cite{guhaniyogi2017bayesian}, \cite{spencer2025bayesian}, \cite{lyu2026bayesian}. 
The effectiveness of this approach depends on how well the original tensor can be approximated by the imposed low-rank structure.

\subsection{Tensor predictor envelope}
\label{subsection:envelope}

The (response) envelope model was proposed by \cite{cook2010envelope} and was subsequently extended to the predictor envelope model by \cite{cook2013envelopes}. The central idea is to jointly model the response and predictors, link the response mean to the covariance structure of the predictors, and distinguish the components that are relevant to the regression from those that are immaterial. \cite{zhang2017tensor} further extended this framework to tensor-valued data. 

Let $(\Gamma_k, \Gamma_{0k}) \in \mathbb{R}^{p_k\times p_k}$ be an orthogonal matrix, where $\Gamma_k\in\mathbb{R}^{p_k\times u_k}$ and $\Gamma_{0k}\in\mathbb{R}^{p_k\times (p_k-u_k)}$, for $k = 1, \ldots, D$. The space spanned by $\Gamma_k$, denoted by $\text{span}(\Gamma_k)$, is called a reducing subspace with respect to the $k$-th mode if 
\begin{align*}
    X \times_k \Gamma_{0k}^\top \indep X \times_k \Gamma_k^\top,
    \qquad 
    Y \indep X \times_k \Gamma_{0k}^\top \mid X \times_k \Gamma_k^\top, 
\end{align*}
where $\indep$ denotes statistical independence. 
The tensor product $\text{span}(\Gamma_D)\otimes \cdots \otimes \text{span}(\Gamma_1)$ is called a reducing subspace. 
In some settings, the independence conditions above can be replaced by uncorrelatedness. 
These conditions imply that $X$ can be decomposed into two mutually independent components along the $k$-th mode. Moreover, conditional on $X \times_k \Gamma_k^\top$, the response $Y$ is independent of the immaterial component $X \times_k \Gamma_{0k}^\top$. 

Assume that the variance of $\text{vec}(X)$ has a separable Kronecker structure,
\begin{align*}
    var(\text{vec}(X)) = \Sigma_D \otimes \cdots \otimes \Sigma_1,
\end{align*}
where $\Sigma_k \in \mathbb{R}^{p_k\times p_k}$ for $k = 1, \ldots, D$. 
Under the regression model (\ref{eq:reg-model}), \cite{zhang2017tensor} showed that the reducing subspaces admit the following parameterization
\begin{align*}
    B = \llbracket \Theta; \Gamma_1, \ldots, \Gamma_D\rrbracket, \qquad 
    \Sigma_k = \Gamma_k\Omega_k\Gamma_k^\top + \Gamma_{0k}\Omega_{0k}\Gamma_{0k}^\top, 
    \quad k = 1, \ldots, D,
\end{align*}
where $\Theta\in\mathbb{R}^{u_1\times \cdots \times u_D}$, 
$\Omega_k \in \mathbb{R}^{u_k\times u_k}$, and 
$\Omega_{0k} \in \mathbb{R}^{(p_k - u_k)\times (p_k - u_k)}$.

The reducing subspace is generally not unique. The inferential target is the intersection of all reducing subspaces, which is referred to as the tensor predictor envelope. Under mild conditions, the tensor predictor envelope exists and is unique. We refer to $(u_1, \ldots, u_D)$ as the structural dimensions of the tensor predictor envelope.

\subsection{Bayesian inference for envelope models}
\label{subsection:review-Bayesian}

Bayesian inference has been studied for both response envelope and predictor envelope models, 
but existing work has been limited to vector-valued data. 
For example, 
\cite{khare2017bayesian} developed a Bayesian approach for response envelope models;  
\cite{lee2022bayesian} proposed a Bayesian predictor envelope model for quantile regression; \cite{chakraborty2024comprehensive} provided a broader treatment of Bayesian envelope models, including both response and predictor envelope formulations; 
and \cite{Zeng2026rolem} developed a robust envelope model for longitudinal data. 

One important issue in Bayesian inference for envelope models is the parameterization of 
$\Sigma = \Gamma\Omega\Gamma^\top + \Gamma_0\Omega_0\Gamma_0^\top$ to ensure identifiability, as well as the specification of appropriate prior distributions for the parameters. 
Three main approaches have been proposed in the literature. 
The first approach \citep{khare2017bayesian} assumes that $(\Gamma, \Gamma_0)$ forms an orthogonal matrix and that $\Omega$ and $\Omega_0$ are diagonal matrices with ordered positive diagonal elements.
The second approach \citep{chakraborty2024comprehensive} represents $\Gamma$ and $\Gamma_0$ as functions of a general matrix $A$, while allowing $\Omega$ and $\Omega_0$ to be general positive definite matrices. 
The third approach \citep{Zeng2026rolem} works directly with span($\Gamma$) and treats $\Omega$ and $\Omega_0$ as general positive definite matrices. It is motivated by the fact that span($\Gamma$) is identifiable in the framework of envelope models, whereas $\Gamma$ and $\Gamma_0$ themselves are not.  
We primarily follow the third approach for our parameterization.

The Grassmann manifold $\mathcal{G}_{m, k}$ is the space of all $k$-dimensional linear subspaces of $\mathbb{R}^m$. Each $k$-dimensional subspace corresponds uniquely to an $m\times m$ idempotent matrix of rank $k$, so that the Grassmann manifold $\mathcal{G}_{m, k}$ can be equivalently represented by 
\begin{align*}
    \mathcal{P}_{m, k} = \{P\in\mathbb{R}^{m\times m}\mid P^\top = P,\ PP = P,\ \text{rank}(P) = k\}.
\end{align*}
\cite{Zeng2026rolem} proposed assigning a matrix Langevin prior distribution to $\mathcal{P}_{m, k}$, with the density $f(P) \propto \text{etr}(MP)$, where $\text{etr}(M) = \exp(\text{tr}(M))$ and $M\in\mathbb{R}^{m\times m}$ is a symmetric matrix. 
For a detailed discussion of distributions on the Grassmann manifold, refer to \cite{chikuse2003statistics}.

A projection matrix $P\in\mathbb{R}^{m\times m}$ with rank $k$ can be parameterized by a matrix $A\in\mathbb{R}^{(m-k)\times k}$. Choose an arbitrary orthogonal matrix $(U_{1}, U_{2})\in\mathbb{R}^{m\times m}$, where $U_1\in\mathbb{R}^{m\times k}$ and $U_2\in\mathbb{R}^{m\times(m-k)}$.
We can find a matrix $\Gamma \in\mathbb{R}^{m\times k}$ with orthonormal columns such that $P = \Gamma\Gamma^\top$. 
Provided that $U_1^\top \Gamma$ is nonsingular, define 
\begin{align*}
	A = (U_{2}^{\top}\Gamma)(U_{1}^{\top}\Gamma)^{-1} \in \mathbb{R}^{(m-k)\times k}.
\end{align*}
The choice of $\Gamma$ is not unique. For any orthogonal matrix $O\in\mathbb{R}^{k\times k}$, 
$\Gamma O$ yields the same projection matrix $P$, and also the same matrix $A$. 
\begin{align*}
P = (\Gamma O)(\Gamma O)^\top = \Gamma\Gamma^\top, \quad 
A = (U_{2}^{\top}\Gamma O)(U_{1}^{\top}\Gamma O)^{-1} = (U_{2}^{\top}\Gamma)(U_{1}^{\top}\Gamma)^{-1}.
\end{align*}

Therefore, we establish a one-to-one mapping between $A$ and the projection matrices $P$ for which $U_1^\top\Gamma$ is nonsingular; this excludes only a measure-zero subset of $\mathcal{P}_{m,k}$.
To fix a unique basis, we set $\Gamma$ and $\Gamma_0$ to be those computed as follows,
\begin{align}
    \label{eq:pandamap}
    \Gamma = (U_{1} + U_{2}A)(I_{k} + A^{\top}A)^{-1/2}, 
    \qquad 
    \Gamma_{0} = (-U_{1}A^{\top} + U_{2})(I_{m-k} + AA^{\top})^{-1/2}.
\end{align}
By this parameterization, we establish a one-to-one mapping between $P$, $A$, and $\Gamma$. 
The Jacobian of this transformation \citep{chikuse2003statistics} is 
\begin{align*}
 J_{P\to A} = |I_{k} + A^{\top}A|^{-m/2}.
\end{align*}

\section{Predictor Envelope Models for Scalar-on-Tensor Regression}
\label{section:model}

This section introduces a Bayesian framework for scalar-on-tensor regression based on the predictor envelope model, referred to as BSTREM. Because tensor notation can be quite complicated, we focus primarily on matrix-valued predictors, or two-dimensional tensors, throughout most of the presentation. The extension to general tensor-valued predictors is discussed in Section~\ref{subsection:tensor-reg}.

\subsection{Scalar-on-matrix regression with predictor envelope} 
\label{subsection:matrix-reg}

Let the observations be $\{(y_i, X_i, Z_i), y_i\in\mathbb{R}, X_i\in\mathbb{R}^{p_1 \times p_2}, Z_i\in\mathbb{R}^q, i = 1, \ldots, n\}$, where $y_i$ is a scalar response, $X_i$ is a matrix-valued predictor, and $Z_i$ is a vector of covariates. The first element of $Z_i$ is typically set to one to represent the intercept.  
Consider the following model, 
\begin{align*}
  y_i =  \gamma^\top Z_i + \langle B, X_i\rangle + \varepsilon_i, 
  \quad 
  \varepsilon_i\sim N(0, \sigma^2),
  \quad 
  i = 1, \ldots, n,
\end{align*}
where $\gamma \in \mathbb{R}^q$, 
$B\in\mathbb{R}^{p_1\times p_2}$, and 
$\sigma^2 > 0$. 
We further assume that $X_i$ follows a matrix-variate normal distribution,
\begin{align*}
  X_i \sim \text{MN}(\mu_X, \Sigma_1, \Sigma_2),
\end{align*}
where $\mu_X\in\mathbb{R}^{p_1 \times p_2}$, 
$\Sigma_1 \in\mathbb{R}^{p_1\times p_1}$, and 
$\Sigma_2 \in\mathbb{R}^{p_2\times p_2}$. 
Consider the predictor envelope structure,
\begin{align*}
  B = \Gamma_1 \eta \Gamma_2^\top,
  \quad 
  \Sigma_j = \Gamma_j \Omega_j \Gamma_j^\top + \Gamma_{0j} \Omega_{0j} \Gamma_{0j}^\top,
  \quad j = 1, 2.
\end{align*}
where $\eta\in\mathbb{R}^{u_1\times u_2}$, and
$\Gamma_j\in\mathbb{R}^{p_j\times u_j}$ and 
$\Gamma_{0j}\in\mathbb{R}^{p_j\times (p_j - u_j)}$ are column-orthogonal matrices satisfying $\Gamma_j^\top\Gamma_j = I_{u_j}$, $\Gamma_{0j}^\top\Gamma_{0j} = I_{p_j - u_j}$, and $\Gamma_j^\top\Gamma_{0j} = 0$. 
Moreover, $\Omega_j\in\mathbb{R}^{u_j\times u_j}$ and
$\Omega_{0j}\in\mathbb{R}^{(p_j-u_j)\times (p_j - u_j)}$ are positive definite matrices.

The identifiability of this model involves two aspects:
the identifiability of $\Sigma_1$ and $\Sigma_2$, which characterize the variance of $X_i$,
and the identifiability of $\Gamma_j$ and $\Gamma_{0j}$ in the predictor tensor structure. 
We discuss these two aspects in turn. 

The matrix-variate normal distribution imposed on $X_i$ is equivalent to a multivariate normal distribution: $\text{vec}(X_i)\sim N(\text{vec}(\mu_X), \Sigma_2\otimes\Sigma_1)$. Hence, the individual covariance matrices $\Sigma_1$ and $\Sigma_2$ are not separately identifiable; only their Kronecker product $\Sigma_2\otimes\Sigma_1$ is identifiable. 
In fact, for any positive constant $c > 0$, replacing $\{\Sigma_1, \Sigma_2\}$ by $\{c\Sigma_1, c^{-1}\Sigma_2\}$ leaves $\Sigma_2\otimes\Sigma_1$ unchanged. Therefore, one constraint is required to ensure the identifiability of $\Sigma_1$ and $\Sigma_2$ \citep{wang2009bayesian, anderlucci2015covariance, gallaugher2018finite}.
Because $\Sigma_j$ is parameterized in terms of $\Gamma_j$, $\Gamma_{0j}$, $\Omega_j$, and $\Omega_{0j}$, we assume that $\Omega_{2, 11} = 1$. 
We explicitly derive the density of an inverse-Wishart distribution subject to this constraint and obtain a parameterization and the associated Jacobian, which facilitate the development of sampling algorithms. See Section~\ref{section:pdm} for a more detailed discussion.

As discussed in Section~\ref{subsection:review-Bayesian}, $\Gamma_j$ and $\Gamma_{0j}$ are not identifiable. 
Instead, the identifiable parameter is the linear subspace $\text{span}(\Gamma_j)$, or equivalently, the corresponding projection matrix $P_j = \Gamma_j\Gamma_j^\top$. Therefore, we include $P_j$, rather than $\Gamma_j$ and $\Gamma_{0j}$, in the set of parameters to be estimated. The matrices $\Gamma_j$ and $\Gamma_{0j}$ are subsequently treated as functions of $P_j$. 

The parameter set to be estimated is 
\begin{align*}
  \theta 
  = \{\mu_X, \gamma, \eta, \sigma^2, 
      P_1, \Omega_1, \Omega_{01}, P_2, \Omega_2, \Omega_{02}\},
 \text{ where $\Omega_{2, 11} = 1$}. 
\end{align*}

\subsection{Prior distributions}
\label{subsection:prior}

The prior distributions are specified as follows.  
We choose conjugate priors for most of the parameters, following the existing literature, including 
\cite{khare2017bayesian}, \cite{chakraborty2024comprehensive}, and \cite{Zeng2026rolem}. 
The prior distribution for $\Omega_2$ is novel and is described in detail in Section~\ref{section:pdm}.
\begin{itemize}
\item 
The prior distribution of $\mu_X$ is noninformative,
\begin{align*}
  \pi(\mu_X) \propto 1. 
\end{align*}

\item 
The prior distribution of $\gamma$ is noninformative,
\begin{align*}
  \pi(\gamma) \propto 1. 
\end{align*}

\item 
Conditionally on $\sigma^2$, 
the prior distribution of $\eta$ is matrix-variate normal $\text{MN}(\xi, \sigma^2\Lambda_1, \Lambda_2)$, 
\begin{align*}
  \pi(\eta\mid\sigma^2)
  \propto 
  (\sigma^2)^{-u_1u_2/2}
  \text{etr}\left( -\frac{1}{2\sigma^2} \Lambda_1^{-1}(\eta - \xi)\Lambda_2^{-1}(\eta - \xi)^\top \right), 
\end{align*}
where $\xi\in\mathbb{R}^{u_1\times u_2}$,  
$\Lambda_1\in\mathbb{R}^{u_1\times u_1}$, and
$\Lambda_2\in\mathbb{R}^{u_2\times u_2}$. 
Set $\Lambda_1$ and $\Lambda_2$ to large matrices for vague priors. 

\item 
The prior distributions of $\Omega_1$, $\Omega_{01}$, $\Omega_{02}$
are independent inverse Wishart distributions. 
\begin{align*}
  \pi(\Omega_1) 
  &\propto 
  |\Omega_1|^{-(k_1 + u_1 + 1)/2}
  \text{etr}\left(-\frac{1}{2}\Psi_1\Omega_1^{-1}\right),
  \\
  \pi(\Omega_{0j}) 
  &\propto 
  |\Omega_{0j}|^{-(k_{0j} + p_j - u_j + 1)/2}
  \text{etr}\left(-\frac{1}{2}\Psi_{0j}\Omega_{0j}^{-1}\right),
  \quad j = 1, 2,
\end{align*}
where $k_1 > u_1-1$, $k_{0j} > p_j-u_j-1$, and $\Psi_1$ and $\Psi_{0j}$ are positive definite matrices. 
For vague priors, set $k_1 = u_1 + 1$ and $k_{0j} = p_j - u_j + 1$, which gives marginally uniform priors on the correlations.

\item 
The prior distribution of $\Omega_2$ is 
\begin{align*}
	\pi(\Omega_2)
   &\propto 
    |\Omega_2|^{-(k_2 + u_2 +1)/2}  
	\left(\text{tr}(\Psi_2\Omega_2^{-1})\right)^{-u_2k_2/2},
\end{align*} 
where $k_2 > u_2-1$ and $\Psi_2$ is positive definite. 
Refer to Section~\ref{section:pdm} for details. 

\item 
The prior distribution of $\sigma^2$ is the inverse gamma distribution,
\begin{align*}
  \pi(\sigma^2) \propto (\sigma^2)^{-a-1}e^{-b/\sigma^2},
\end{align*}
where $a > 0$ and $b > 0$. 

\item 
The prior distribution of $P_1$ and $P_2$ are, respectively, 
\begin{align*}
  \pi(P_j) \propto \text{etr}(M_jP_j),
\end{align*}
where $M_j \in \mathbb{R}^{p_j\times p_j}$ is positive definite. 
When $M_j = I_{p_j}$, $P_j$ is uniform on the Grassmann manifold;
see \citet[Section 2.3]{Zeng2026rolem} for a discussion. 
\end{itemize}

\subsection{Posterior distributions}
\label{subsection:posterior}

The density of the joint posterior distribution of $\theta$ is 
\begin{equation}
\label{eq:jointpost}
\begin{aligned}
  \pi(\theta\mid Y, X)
 &\propto 
 \pi(Y\mid X, \theta)\pi(X\mid\theta) \pi(\mu_X) \pi(\gamma) \pi(\eta\mid\sigma^2)\pi(\sigma^2) \\
 &\qquad \cdot \pi(P_1)\pi(\Omega_1)\pi(\Omega_{01}) \pi(P_2)\pi(\Omega_2) \pi(\Omega_{02}).
\end{aligned}
\end{equation}
Refer to the supplementary material for an explicit expression of the joint density. 

Let $y_{c, i}$ denote the residual obtained by regressing $y_i$ on $Z_i$. 
Let $\tilde{X}_i = X_i - \bar X$ denote the centered tensor predictor, and let $X_{c, i}$ denote the residual obtained by regressing $\tilde X_i$ on $Z_i$. We further introduce the following notation.
\begin{align*}
    S_{YY} = \sum_{i=1}^n y_{c, i}^2 \in \mathbb{R}, \quad 
    S_{YX} = \sum_{i=1}^n y_{c, i}X_{c, i} \in \mathbb{R}^{p_1\times p_2}, \quad  
    S_{XX} = \sum_{i=1}^n \text{vec}(X_{c, i})\text{vec}(X_{c, i})^\top \in \mathbb{R}^{p_1p_2\times p_1p_2}, 
\end{align*}
and 
\begin{align*}
    A_{\Gamma} 
    &= (\Lambda_2\otimes\Lambda_1)^{-1} + (\Gamma_2\otimes\Gamma_1)^\top S_{XX} (\Gamma_2\otimes \Gamma_1)
    \in\mathbb{R}^{u_1u_2\times u_1u_2}, \\
    \tilde\xi 
    &= \Lambda_1^{-1} \xi \Lambda_2^{-1} + \Gamma_1^\top S_{YX}\Gamma_2 \in\mathbb{R}^{u_1\times u_2}, \\
    Q_{\Gamma} 
    &= S_{YY} + \text{tr}(\Lambda_1^{-1}\xi\Lambda_2^{-1}\xi^\top) 
    - \text{vec}(\tilde\xi)^\top A_{\Gamma}^{-1} \text{vec}(\tilde\xi) \in \mathbb{R}. 
\end{align*}
Note that $A_{\Gamma}$, $\tilde\xi$, and $Q_{\Gamma}$ depend on $\Gamma_1$ and $\Gamma_2$, or equivalently, $P_1$ and $P_2$, but not $\Omega_j$ or $\Omega_{0j}$. 

To facilitate posterior sampling, we integrate out $\mu_X$, $\gamma$, $\sigma^2$, and $\eta$ from the joint posterior distribution. Let $\theta^* = \{\Omega_1, \Omega_{01}, \Omega_2, \Omega_{02}, P_1, P_2\}$ denote the remaining parameters. The resulting marginal posterior density of $\theta^*$ is as follows. 
\begin{align*}
 \pi(\theta^*\mid Y, X)
 &\propto 
 \left(2b + Q_{\Gamma}\right)^{-(2a + n-q)/2}|A_{\Gamma}|^{-1/2}  \\
 &\qquad \cdot 
  |\Sigma_1|^{-(n-1)p_2/2}|\Sigma_2|^{-(n-1)p_1/2}
 \text{etr}\left(-\frac{1}{2}\sum_{i=1}^n\Sigma_1^{-1}\tilde X_i\Sigma_2^{-1}\tilde X_i^\top\right) \\
 &\qquad \cdot \pi(P_1)\pi(\Omega_1)\pi(\Omega_{01}) \pi(P_2)\pi(\Omega_2) \pi(\Omega_{02}). 
\end{align*}
Let $\theta^*_{-\Omega_1}$ denote the set of all remaining parameters in $\theta^*$ except $\Omega_1$. The notation for other parameters is defined analogously. 
The conditional distributions of parameters are derived as follows. 
\begin{itemize}
\item 
The conditional distributions of $\Omega_1$, $\Omega_{01}$, $\Omega_{02}$ are inverse Wishart distributions. 
\begin{align*}
  \Omega_1 \mid \theta^*_{-\Omega_1}, Y, X &\sim W^{-1}
  \left(k_1 + (n-1)p_2, \Psi_1 +  \Gamma_1^\top\sum_{i=1}^n\tilde X_i\Sigma_2^{-1}\tilde X_i^\top\Gamma_1\right), \\
  \Omega_{01} \mid \theta^*_{-\Omega_{01}}, Y, X&\sim W^{-1}
  \left(k_{01} + (n-1)p_2, \Psi_{01} +  \Gamma_{01}^\top\sum_{i=1}^n\tilde X_i\Sigma_2^{-1}\tilde X_i^\top\Gamma_{01}\right), \\
  \Omega_{02} \mid \theta^*_{-\Omega_{02}}, Y, X&\sim W^{-1}
  \left(k_{02} + (n-1)p_1, \Psi_{02} +  \Gamma_{02}^\top\sum_{i=1}^n\tilde X_i^\top\Sigma_1^{-1}\tilde X_i\Gamma_{02}\right). 
\end{align*}

\item 
The conditional distribution of $\Omega_2$ does not belong to a standard distribution family. Its log-density is, after dropping some constants,  
\begin{align*}
  -\frac{k_2 + (n-1)p_1 + u_2 +1}{2} \log|\Omega_2|
 -\frac{1}{2}\text{tr}\left(\sum_{i=1}^n\Sigma_1^{-1}\tilde X_i\Sigma_2^{-1}\tilde X_i^\top\right) 
  -\frac{u_2k_2}{2}
  \log\left(\text{tr}(\Psi_2\Omega_2^{-1})\right). 
\end{align*}

\item 
The conditional distribution of $P_j$, for $j = 1, 2$, does not belong to a standard distribution family. Its log-density is, after dropping some constants, 
\begin{align*}
  -\frac{2a + n- q}{2} \log(2b + Q_{\Gamma})
  -\frac{1}{2}\log|A_{\Gamma}| 
  -\frac{1}{2}\text{tr}\left(\sum_{i=1}^n\Sigma_1^{-1}\tilde X_i\Sigma_2^{-1}\tilde X_i^\top\right) 
  + \text{tr}(M_jP_j). 
\end{align*}
\end{itemize}
Although the conditional distributions of some parameters belong to standard distribution families, others do not. Therefore, we sample $\theta^*$ using a Metropolis-within-Gibbs algorithm. 
A detailed discussion of the implementation is provided in Section~\ref{section:implementation}. 

\subsection{Scalar-on-tensor regression}
\label{subsection:tensor-reg}

The discussion in the preceding subsections for scalar-on-matrix regression can be easily extended to the more general scalar-on-tensor regression setting. 

Let the iid observations be $\{(y_i, X_i, Z_i), y_i\in\mathbb{R}, X_i\in\mathbb{R}^{p_1 \times p_2 \times \cdots \times p_D}, Z_i\in\mathbb{R}^q, i = 1, \ldots, n\}$. Consider the following model, 
\begin{align*}
  y_i =  \gamma^\top Z_i + \langle B, X_i\rangle + \varepsilon_i, 
  \quad 
  \varepsilon_i\sim N(0, \sigma^2),
  \quad 
  i = 1, \ldots, n,
\end{align*}
where $\gamma \in \mathbb{R}^q$, 
$B\in\mathbb{R}^{p_1\times p_2 \times \cdots \times p_D}$, and 
$\sigma^2 > 0$. 
We further assume that $X$ follows a tensor normal distribution \citep{manceur2013maximum},
\begin{align*}
  X_i \sim \text{N}_{p_1,p_2,\ldots,p_D}(\mu_X, \Sigma_1, \Sigma_2,\ldots,\Sigma_D),
\end{align*}
where $\mu_X\in\mathbb{R}^{p_1 \times p_2 \times \cdots \times p_D}$
and $\Sigma_j \in\mathbb{R}^{p_j\times p_j}$ for $j = 1, \ldots, D$.
Consider the predictor envelope structure,
\begin{align*}
  B = \llbracket \eta; \Gamma_1, \ldots, \Gamma_D\rrbracket,
  \qquad 
  \Sigma_j = \Gamma_j \Omega_j \Gamma_j^\top + \Gamma_{0j} \Omega_{0j} \Gamma_{0j}^\top,
  \quad j = 1, 2, \ldots, D,
\end{align*}
where   
$\eta\in\mathbb{R}^{u_1\times u_2 \times \cdots \times u_D}$,
$\Gamma_j\in\mathbb{R}^{p_j\times u_j}$, 
$\Gamma_{0j}\in\mathbb{R}^{p_j\times (p_j - u_j)}$, 
$\Omega_j\in\mathbb{R}^{u_j\times u_j}$,
and $\Omega_{0j}\in\mathbb{R}^{(p_j-u_j)\times (p_j - u_j)}$. 
The parameter set to be estimated becomes 
\begin{align*}
  \theta 
  = \{\mu_X, \gamma, \eta, \sigma^2, 
      P_j, \Omega_j, \Omega_{0j},
      j = 1, 2, \ldots, D\}.
\end{align*}
The discussion on the identifiability in Section~\ref{subsection:matrix-reg} can be extended as follows.
\begin{itemize}
\item 
The individual covariance matrices $\Sigma_j$ for $j = 1,2,\ldots, D$ are not individually identifiable; however, their Kronecker product, $\Sigma_D\otimes \cdots \otimes \Sigma_1$, is identifiable. 
Hence, we need to impose $D - 1$ constraints to ensure identifiability. 
One possible approach is to set the $(1, 1)$ entry of $\Omega_2, \Omega_3, \ldots, \Omega_D$ to 1, that is, $\Omega_{j, 11} = 1$ for $j=2,\ldots, D$. 

\item 
The matrices $\Gamma_j$ and $\Gamma_{0j}$ are not individually identifiable;
however, their corresponding projection matrix $P_j = \Gamma_j\Gamma_j^\top$ is identifiable. 
Hence, we include $P_j$ instead of $\Gamma_j$ and $\Gamma_{0j}$ in the list of parameters to be estimated. 
The matrices $\Gamma_j$ and $\Gamma_{0j}$ are treated as functions of $P_j$. 
\end{itemize}
Similarly, we can integrate out $\{\mu_X, \gamma, \eta, \sigma^2\}$ to obtain the marginal posterior distribution of $\theta^* = \{P_j, \Omega_j, \Omega_{0j}, j = 1, \ldots, D\}$. We can then implement a Metropolis-within-Gibbs algorithm to sample $\theta^*$ from its marginal posterior distribution. 
The details are omitted to save space. 

\section{Constrained Positive Definite Matrices}
\label{section:pdm}

This section discusses distributions for positive definite matrices with the $(1, 1)$ entry fixed at 1. 
Although such constrained positive definite matrices have appeared in the existing literature, their density functions have not been explicitly derived. We derive the density of this class of constrained positive definite matrices and propose a convenient parameterization. We also derive the Jacobian associated with the proposed parameterization. 
The results will be used to specify the prior distribution for $\Omega_2$ in BSTREM and may also be applicable to similar constrained positive definite matrix parameters arising in other models. 

Let $\mathbb{S}_+^u$ denote the set of all $u\times u$ positive definite matrices, and $\tilde{\mathbb{S}}_+^u = \{\Omega\in\mathbb{S}_+^u : \Omega_{11} = 1\}$ denote the set of constrained positive definite matrices.
The most common distributions on $\mathbb{S}_+^u$ are Wishart and inverse Wishart distributions. 
For any $\Omega\in\mathbb{S}_+^u$, $\tilde\Omega = \Omega/\Omega_{11} \in \tilde{\mathbb{S}}_+^u$, where $\Omega_{11}$ is the $(1, 1)$ entry of $\Omega$. 
The following proposition derives the distribution of $\tilde\Omega$ if $\Omega$ follows an inverse Wishart distribution. 
Similar results can be obtained when $\Omega$ follows a Wishart distribution; we omit the details here for brevity.

\begin{proposition}
Let $\Omega$ follow an inverse Wishart distribution with $k > u-1$ degrees of freedom and scale matrix $\Psi\in\mathbb{S}^{u}_{+}$. The density of $\tilde\Omega = \Omega/\Omega_{11} \in \tilde{\mathbb{S}}_{+}^{u}$ is 
\begin{align*}
	f(\tilde\Omega)
   &= \frac{\Gamma(uk/2)}{\Gamma_{u}(k /2)} 
    \cdot |\Psi|^{k /2} \cdot |\tilde\Omega|^{-(k + u +1)/2}  
	\left(\text{tr}(\Psi\tilde\Omega^{-1})\right)^{-uk/2},
\end{align*} 
where $\Gamma(\cdot)$ is the Gamma function and $\Gamma_{u}(\cdot)$ is the multivariate Gamma function. 
\label{prop:distr}
\end{proposition}

Note that this density is invariant to the scaling of $\Psi$, that is, $\Psi$ and $a\Psi$ yield the same density function for any $a > 0$. For a vague prior, we may choose a small number of degrees of freedom such as $k = u + 1$ or $k = u+2$.

A constrained positive definite matrix $\tilde\Omega\in\tilde{\mathbb{S}}_+^u$ has $u(u+1)/2-1$ free parameters and lies on a manifold. It is therefore useful to construct a parameterization that maps $\tilde\Omega\in\tilde{\mathbb{S}}_+^u$ to $\mathbb{R}^{u(u+1)/2-1}$. We present one such parameterization below, inspired by the Cholesky decomposition of a positive definite matrix. 
We can parameterize $\tilde\Omega\in\tilde{\mathbb{S}}_+^u$ as
\begin{align*}
	\tilde\Omega 
    = LL^\top
	= \begin{pmatrix}
	1 & b^\top \\ b & bb^\top + \tilde L\tilde L^\top
	\end{pmatrix},
    \quad 
    L = 
    \begin{pmatrix}
	1 & 0 \\ b & \tilde L
	\end{pmatrix},
\end{align*}
where $b\in\mathbb{R}^{u-1}$ is a vector and $\tilde L$ is a lower-triangular matrix with positive diagonal entries. 
The parameterization exists and is unique because of the existence and uniqueness of the Cholesky decomposition for a positive definite matrix. 
This parameterization shows that the $u(u+1)/2-1$ free parameters of $\tilde\Omega$ can be represented by the $u-1$ elements of $b$ and $u(u-1)/2$ non-zero elements of $\tilde L$. 
The Jacobian of this transformation is 
\begin{align*}
	J_{\tilde\Omega\to L} 
	= 2^{u-1}L_{22}^{u-1} \cdots L_{uu}  
	= 2^{u-1}\prod_{i=2}^{u} L_{ii}^{u-i+1}. 
\end{align*}
The derivation is essentially the same as that of Theorem 2.1.9 in \cite{muirhead1982aspects}.
Since the diagonal elements of $\tilde L$ are all positive, we can apply a log transformation to them. Specifically, define  
\begin{align*}
\phi_{ii} = \log(L_{ii}), \quad \phi_{ij} = L_{ij},\text{ for } i > j, \quad 
\phi_{ij} = 0, \text{ otherwise}.
\end{align*}
Therefore, 
$\phi_{11} = 0$, 
$(\phi_{21}, \dots, \phi_{u1}) = b^\top$, 
$(\phi_{22}, \dots, \phi_{uu})$ are the log diagonal entries of $\tilde L$,
and the remaining $\phi_{ij}$ correspond to the off-diagonal entries of $\tilde L$. 
The Jacobian of the resulting transformation $\tilde\Omega \to \phi$ is 
\begin{align*}
	J_{\tilde\Omega\to \phi} 
	= 2^{u-1} \prod_{i=2}^{u} L_{ii}^{u-i+1} \cdot \prod_{i=2}^{u} L_{ii}
	= 2^{u-1} \prod_{i=2}^{u} L_{ii}^{u-i+2}.
\end{align*}

\section{Implementation}
\label{section:implementation}

This section discusses implementation details, including posterior sampling, specification of hyperparameters for the prior distributions, selection of initial values, and determination of the dimension of the tensor predictor envelope.

\subsection{Metropolis-within-Gibbs algorithm}
\label{subsec:mwg}

Section~\ref{subsection:posterior} derives the joint posterior distribution of $\theta$ and the marginal posterior distribution of $\theta^*$ after integrating out $\mu_X$, $\gamma$, $\sigma^2$, and $\eta$. To sample from the posterior distribution, we first sample $\theta^*$ and then generate samples of $\mu_X$, $\gamma$, $\sigma^2$, and $\eta$ as needed. 

Recall that $\theta^* = \{\Omega_1, \Omega_{01}, \Omega_2, \Omega_{02}, P_1, P_2\}$. We sample these parameters sequentially. Some of their conditional distributions belong to standard distribution families, whereas others do not. Therefore, we implement a Metropolis-within-Gibbs sampling algorithm. Starting from an initial value ${\theta^*}^{(0)}$, we sample from the posterior distribution according to the following steps. 
\begin{itemize}
\item 
Sample $\Omega_1$ from the inverse Wishart distribution 
\begin{align*}
W^{-1}
  \left(k_1 + (n-1)p_2, 
  \Psi_1 + \Gamma_1^\top\sum_{i=1}^n\tilde X_i\Sigma_2^{-1}\tilde X_i^\top\Gamma_1
  \right). 
\end{align*}

\item 
Sample $\Omega_{01}$ from the inverse Wishart distribution
\begin{align*}
W^{-1}
  \left(k_{01} + (n-1)p_2, 
  \Psi_{01} + \Gamma_{01}^\top\sum_{i=1}^n\tilde X_i\Sigma_2^{-1}\tilde X_i^\top\Gamma_{01}
  \right). 
\end{align*}

\item 
Sample $\Omega_{02}$ from the inverse Wishart distribution
\begin{align*}
W^{-1}
  \left(k_{02} + (n-1)p_1, 
  \Psi_{02} + \Gamma_{02}^\top\sum_{i=1}^n\tilde X_i^\top\Sigma_1^{-1}\tilde X_i\Gamma_{02}
  \right).
\end{align*}

\item 
Sample $\Omega_2$ using a Metropolis-Hastings step. 
Reparameterize $\Omega_2$ in terms of $\phi$ as described in Section~\ref{section:pdm}. The joint density of $\phi$ is given by $f(\Omega_2\mid \theta^*_{-\Omega_2}, Y, X) J_{\Omega_2 \to \phi}$, where $f(\Omega_2\mid \theta^*_{-\Omega_2}, Y, X)$ denotes the conditional density of $\Omega_2$ derived in Section~\ref{subsection:posterior} and $J_{\Omega_2 \to \phi}$ denotes the Jacobian of the transformation derived in Section~\ref{section:pdm}. We then use a standard random walk proposal to sample $\phi$, with the increment generated from $N(0, \delta_{\Omega_2})$. 
Finally, compute samples of $\Omega_2$ from the sampled values of $\phi$. 


\item 
Sample $P_j$ using a Metropolis-Hastings step. 
Reparameterize $P_j$ in terms of $A_j$ as described in Section~\ref{subsection:envelope}. 
The density of $A_j$ is given by $f(P_j\mid \theta^*_{-P_j}, Y, X) J_{P_j\to A_j}$, where $f(P_j\mid \theta^*_{-P_j}, Y, X)$ denotes the conditional density of $P_j$ derived in Section~\ref{subsection:posterior} and $J_{P_j\to A_j}$ denotes the Jacobian of the transformation discussed in Section~\ref{subsection:envelope}. 
We then use a standard random walk proposal to sample $A_j$, with the increment generated from $N(0, \delta_{P_j})$. Finally, compute $P_j$, $\Gamma_j$, and $\Gamma_{0j}$ from the sampled value of $A_j$. 

\end{itemize} 

The tuning parameters $\delta_{\Omega_2}$, $\delta_{P_1}$, and $\delta_{P_2}$ control the acceptance rates of the Metropolis-Hastings steps. We choose these tuning parameters such that the resulting acceptance rates fall within the range $(0.25, 0.45)$.

To improve computational efficiency, we precompute and cache some quantities that do not depend on the parameters being sampled. For example, the terms involving $\tilde X_i$ in the following expressions can be precomputed before the sampling procedure. 
\begin{align*}
  \text{tr}\left(\sum_{i=1}^n \Sigma_1^{-1}\tilde X_i\Sigma_2^{-1}\tilde X_i^\top\right)
  &= \text{tr}\left((\Sigma_2^{-1}\otimes \Sigma_1^{-1}) 
  \sum_{i=1}^n \text{vec}(\tilde X_i)\text{vec}(\tilde X_i)^\top\right), \\
  \text{vec}\left(\sum_{i=1}^n\tilde X_i\Sigma_2^{-1}\tilde X_i^\top \right)
  &= \sum_{i=1}^{n}(\tilde X_{i} \otimes \tilde X_{i}) \text{vec}(\Sigma_{2}^{-1}).
\end{align*}

The parameters $\mu_X$, $\gamma$, $\sigma^2$, and $\eta$ can be sampled either at the end of each iteration of the Metropolis-within-Gibbs algorithm or in batches after all samples of $\theta^*$ have been generated. They are generated sequentially as follows. 
\begin{itemize}
\item 
Sample $\sigma^2$ from the inverse Gamma distribution 
$\text{IG}(a + (n-q)/2, b + Q_{\Gamma}/2)$.

\item 
Sample $\eta$ in terms of $\text{vec}(\eta)$ from the multivariate normal distribution 
$\text{N}(\mu_{\eta}, \sigma^2\Sigma_{\eta})$, where
\begin{align*}
  \Sigma_{\eta}
  &= ((\Lambda_2\otimes\Lambda_1)^{-1} + X_{\eta}^\top P_ZX_{\eta})^{-1}, \\
  \mu_{\eta} 
  &= \Sigma_{\eta} ((\Lambda_2\otimes\Lambda_1)^{-1}\text{vec}(\xi) + X_{\eta}^\top P_ZY),
\end{align*}
and $P_Z = I_n - Z(Z^\top Z)^{-1}Z^\top$ and $X_{\eta} \in \mathbb{R}^{n\times u_1u_2}$ with each row of $X_{\eta}$ being $\text{vec}(\Gamma_1^\top\tilde X_i\Gamma_2)^\top$. 

\item 
Sample $\gamma$ from the multivariate normal distribution 
$\text{N}(\mu_{\gamma}, \sigma^2\Sigma_{\gamma})$,
where \\
$\mu_{\gamma} = (Z^\top Z)^{-1}Z^\top R$, 
$\Sigma_{\gamma} = (Z^\top Z)^{-1}$, and
$R$ is a vector with elements being $r_i = y_i - \langle B, X_i\rangle$. 
\item 
Sample $\mu_X$ from the matrix-variate normal distribution $\text{MN}(\bar X, \Sigma_1/n, \Sigma_2)$. 
\end{itemize}

\subsection{Hyperparameters in prior distributions}
\label{subsec:hyper}

The hyperparameters for the prior distributions of $\eta$, $\Omega_1$, $\Omega_2$, $\Omega_{01}$, $\Omega_{02}$, $\sigma^2$, $P_1$, and $P_2$ must be specified. When prior knowledge is available, users may choose these hyperparameters accordingly to reflect their prior belief. When prior information is limited or unavailable, we recommend the following settings to obtain vague priors:

\begin{itemize}
\item 
For the prior on $\eta$, set $\xi = 0$, $\Lambda_1 = 1000 I_{u_1}$, and $\Lambda_2 = I_{u_2}$.

\item 
For the prior on $\Omega_j$,
set $k_j=u_j+1$ and $\Psi_j = 0.001 I_{u_j}$, for $j=1,2$. 

\item 
For the prior on $\Omega_{0j}$, 
set $k_{0j} = (p_j-u_j)+1$ and $\Psi_{0j} = 0.001 I_{p_j-u_j}$, for $j=1,2$. 
   
\item 
For the prior on $\sigma^2$, set $a = 0.001$ and $b = 0.001$.
   
\item 
For the prior on $P_j$, set $M_j = I_{p_j}$, for $j = 1, 2$. 
\end{itemize}

\subsection{Initialization}

Under mild regularity conditions, an MCMC chain will converge to the target distribution when it runs for a sufficiently long number of iterations, regardless of its initial value. In practice, however, to ensure faster convergence, we recommend initializing the chain using raw estimates of the parameters. Specifically, the initial values can be computed as follows. 
\begin{itemize}
\item 
Compute the mean $\bar X$ of $X_i$ and set $\mu_X^{(0)} = \bar X$. 
\item 
Compute $S_1$ and $S_2$ as follows 
\begin{align*}
    S_1 = \frac{1}{n-1} \sum_{i=1}^n (X_i - \bar X)(X_i - \bar X)^\top, \qquad 
    S_2 = \frac{1}{n-1} \sum_{i=1}^n (X_i - \bar X)^\top(X_i - \bar X),
\end{align*}
and set $\Sigma_2^{(0)} = S_2 / S_{2, 11}$ and $\Sigma_1^{(0)} = S_1 / \text{tr}(\Sigma_2^{(0)})$. 

\item 
Compute the least squares estimates by regressing $y$ on $X$ and $Z$, adding a small ridge penalty if $n <p$. 
Set $\gamma^{(0)}$ to be the estimated coefficients corresponding to $Z$ and $\hat B$ to be the estimated coefficients corresponding to $X$. 

\item 
Compute the singular value decomposition of $\hat B$ as $ \hat B = UDV^\top$. 

\item 
Set $\Gamma_1$ to be the first $u_1$ columns of $U$ and $\Gamma_2$ to be the first $u_2$ columns of $V$.

\item 
Compute $P_j = \Gamma_j\Gamma_j^\top$ for $j = 1, 2$ and then compute $\Gamma_j$ and $\Gamma_{0j}$ according to the parameterization in Section~\ref{subsection:review-Bayesian}.

\item 
Compute $\eta^{(0)} = {\Gamma_1^{(0)}}^\top \hat B \Gamma_2^{(0)}$, 
$\Omega_j^{(0)} = {\Gamma_j^{(0)}}^\top\Sigma_j^{(0)}\Gamma_j^{(0)}$, 
and $\Omega_{0j}^{(0)} = {\Gamma_{0j}^{(0)}}^\top\Sigma_j^{(0)}\Gamma_{0j}^{(0)}$ for $j = 1, 2$.

\item 
Let $c = \Omega_{2, 11}$.  Scale the original matrices as 
$\Omega_{2} = \Omega_2 / c$, $\Omega_{02}= \Omega_{02} / c$,
$\Omega_1 = c\Omega_1$, and $\Omega_{01} = c\Omega_{01}$.
\end{itemize}

\subsection{Determining structural dimension}
\label{subsection:determinedimension}

The structural dimensions of the tensor predictor envelope, $u_1$ and $u_2$, need to be determined when applying BSTREM. It is a model selection problem, and a rich literature has been developed on this topic in Bayesian inference. In this section, we focus on BIC. 


The BIC (Bayesian information criterion, \cite{schwarz1978estimating}) is defined as 
\begin{align*}
    \text{BIC} = -2 \log L + p_{\text{BIC}} \log n,
\end{align*}
where $L$ denotes the maximized likelihood, $p_{\text{BIC}}$ is the effective number of parameters, and $n$ is the sample size. In practice, $L$ can be approximated by the maximum likelihood value observed across MCMC draws. For BSTREM, the effective number of parameters used in BIC is 
\begin{align*}
    p_{\text{BIC}} 
    = q+u_1u_2+p_1p_2+\frac{p_1(p_1+1)}{2}+\frac{p_2(p_2+1)}{2}.
\end{align*}
This total includes 
$q$ parameters in $\gamma$, 
one parameter in $\sigma^2$, 
$u_1u_2$ parameters in $\eta$, 
$p_1p_2$ parameters in $\mu_X$, 
$u_1(p_1 - u_1)$ parameters in $P_1$, 
$u_1(u_1 + 1)/2$ parameters in $\Omega_1$, 
$(p_1-u_1)(p_1-u_1+1)/2$ parameters in $\Omega_{01}$,
$u_2(p_2 - u_2)$ parameters in $P_2$,  
$u_2(u_2 + 1)/2 - 1$ parameters in $\Omega_2$, and 
$(p_2-u_2)(p_2-u_2+1)/2$ parameters in $\Omega_{02}$. 

The BIC provides a trade-off between goodness-of-fit and model complexity, with a smaller BIC value indicating a better model. Comparing two models using BIC is asymptotically equivalent to computing the Bayes factor \citep{kass1995bayes}. Specifically, for two models $M_1$ and $M_2$, the Bayes factor $\text{BF}_{12}$ can be approximated by $\text{BF}_{12} \approx \exp(-(\text{BIC}_1 - \text{BIC}_2)/2)$, where $\text{BIC}_1$ and $\text{BIC}_2$ denote the BIC values for $M_1$ and $M_2$, respectively. Thus, a difference of $\text{BIC}_1 - \text{BIC}_2 \leq -6$ corresponds to $\text{BF}_{12} \geq e^3 \approx 20$,  providing strong evidence in favor of $M_1$ over $M_2$ \citep{kass1995bayes}.

To determine the structural dimension of tensor predictor envelope, we consider different choices of $(u_1, u_2)$ and compute the corresponding BIC. The structural dimension is then selected as the pair $(u_1, u_2)$ that yields the smallest BIC value.

\section{Examples}
\label{section:examples}

This section evaluates the performance of BSTREM using synthetic data. 
For simplicity, the simulation study includes only an intercept in addition to the tensor predictor.
The real-data analysis in Section~\ref{sec:real-data} incorporates additional covariates. 

\subsection{Comparison with existing methods}
\label{subsection:simulation}

This subsection compares the performance of BSTREM with the following four alternative methods under various settings. For a fair comparison, the prior distributions of these methods are chosen to be as similar as possible to those used in BSTREM. Details of their implementations are provided in the supplementary material. 
\begin{itemize}
\item 
{\em Bayesian linear regression} (BLR). 
The tensor predictor is vectorized, and its tensor structure is ignored.
No dimension-reduction structure is imposed on the model. 
This standard model, as described in \cite{gelman2013bayesian}, serves as a benchmark.

\item 
{\em Bayesian predictor envelope model} (PEM). 
The tensor predictor is vectorized, and its tensor structure is ignored.
We implement the predictor envelope model for vector-valued predictors proposed by \cite{chakraborty2024comprehensive}, using a different prior specification.

\item 
{\em Bayesian tensor regression via rank-3 CP decomposition} (CP3). 
The coefficient tensor $B$ is assumed to admit a CP decomposition of rank $3$.

\item 
{\em Bayesian tensor regression via rank-$u$ CP decomposition} (CPu). 
The rank of the CP decomposition of $B$ is set equal to the true rank of the signal.
\end{itemize}
\cite{zhang2017tensor} set the CP rank to 3 in all simulation settings. We also consider the case in which the CP rank is set to the true rank of the signal, ensuring that the Bayesian tensor regression method is not disadvantaged by potential rank misspecification.

\begin{figure}[htbp]
\centering
\includegraphics[width = 0.65\textwidth]{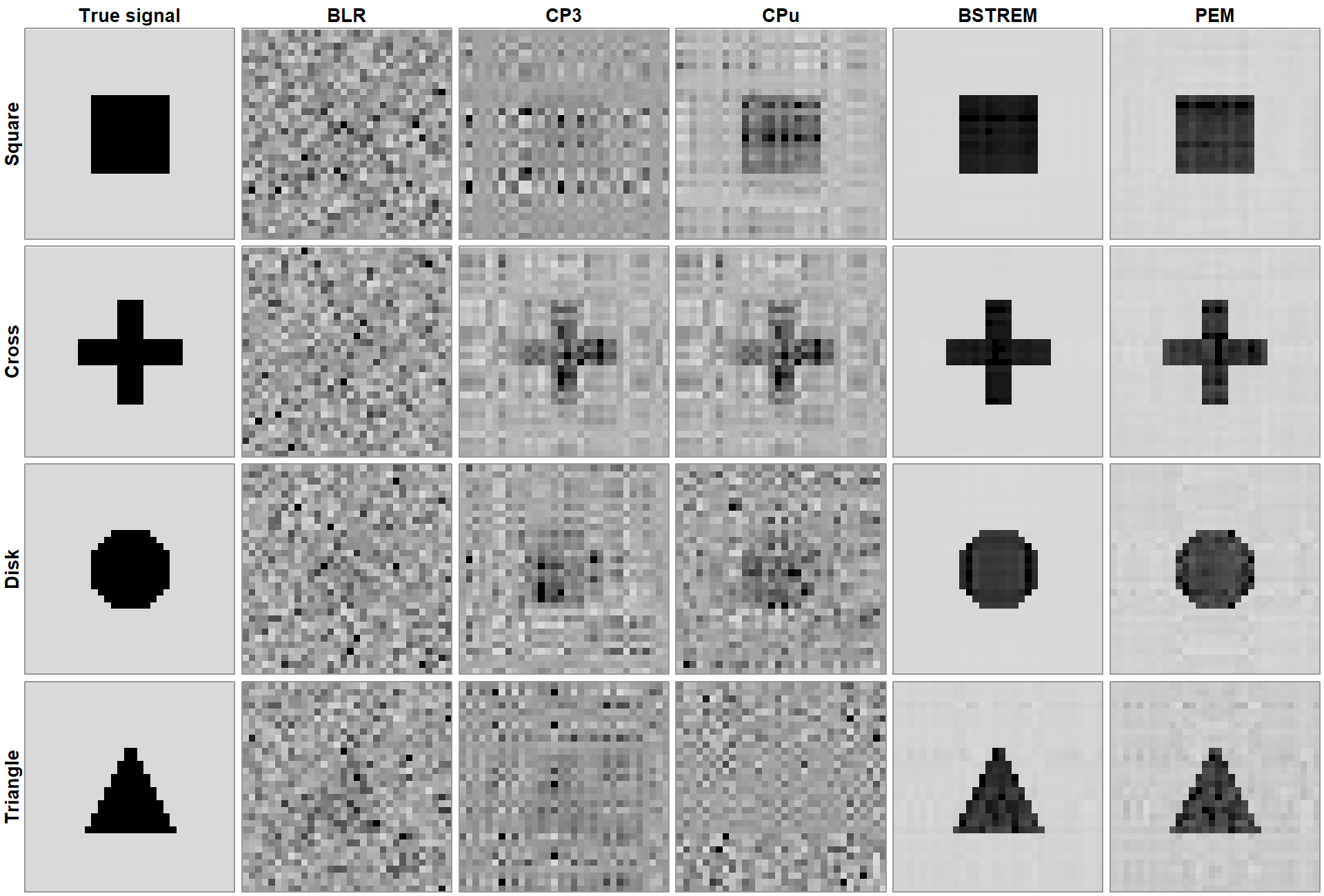}
\caption{
Estimated coefficient matrices $B$ ($32\times 32$) under Model~I with $n = 500$.
The rows correspond to the four signal shapes: square, cross, disk, triangle.
The first column shows the true coefficient matrices, 
and the remaining columns show the estimates obtained by BLR, CP3, CPu, BSTREM, and PEM, respectively. 
Darker pixels indicate larger values, and each panel uses its own gray scale.
}
\label{fig:recovery}
\end{figure}

The synthetic datasets are generated following the simulation setup of \cite{zhang2017tensor}. 
The coefficient matrix $B \in \mathbb{R}^{p_1 \times p_2}$ takes values of either 0.1 or 1, 
where the entries equal to 1 form one of four shapes: a square, a cross, a disk, or a triangle, 
as illustrated in Figure~\ref{fig:recovery}. 
For each observation, we generate a predictor matrix $X_i \in \mathbb{R}^{p_1 \times p_2}$ from 
the matrix-variate normal distribution 
$\text{MN}(0_{p_1\times p_2}, \Sigma_1, \Sigma_2)$, 
where $\Sigma_1$ and $\Sigma_2$ are specified under three different settings:
\begin{itemize}
\item 
{\em Model I}.
This setting favors BSTREM. 
Let $u = \operatorname{rank}(B)$ and write 
the singular value decomposition of $B$ as $B = G_1DG_2^\top$, 
where $G_k \in \mathbb{R}^{p_k\times u}$ has orthonormal columns.
Set $\Gamma_k = G_kO_k$, where $O_k\in\mathbb{R}^{u\times u}$ is a random orthogonal matrix.
Let $\Gamma_{0k}$ be a matrix whose columns form an orthonormal basis for the orthogonal complement 
of the column space of $\Gamma_k$. We then set 
\begin{align*}
\Sigma_k = \Gamma_k\Omega_k\Gamma_k^\top + \Gamma_{0k}\Omega_{0k}\Gamma_{0k}^\top,
\qquad 
\Omega_k = I_u,
\quad 
\Omega_{0k} = 0.01\,I_{p_k-u},
\qquad k = 1, 2.
\end{align*}

\item 
{\em Model II}.
This setting favors Bayesian linear regression and Bayesian tensor regression via CP decomposition. 
We set $\Sigma_1 = I_{p_1}$ and $\Sigma_2 = I_{p_2}$. 

\item 
{\em Model III}.
This setting violates the assumed envelope structure.  
Set $\Sigma_k = A_kA_k^\top / \|A_kA_k^\top\|_F$, 
where $A_k\in\mathbb{R}^{p_k\times p_k}$ has independent uniform$(0,1)$ entries for $k = 1, 2$.
\end{itemize}
The response is then generated according to  
\begin{align*}
    y_i = \alpha + \langle B, X_i \rangle + \varepsilon_i,
    \quad 
    \varepsilon_i \sim N(0,\sigma^2), 
\end{align*}
where $\alpha = 0$ and $\sigma^2 = 1$.
Each synthetic dataset is generated under one of the following settings: 
\begin{itemize}
\item Number of observations: $n \in \{250, 500, 1000\}$.
\item Predictor dimensions: $p_1 = p_2 = p \in \{16, 32\}$.
\item Envelope dimensions, determined by the signal shape:  
    \begin{itemize}
        \item square: $(u_1, u_2) = (2, 2)$.
        \item cross: $(u_1, u_2) = (3, 3)$.
        \item disk: $(u_1, u_2) = (3, 3)$ when $p = 16$, and $(5, 5)$ when $p = 32$.
        \item triangle: $(u_1, u_2) = (4, 4)$ when $p = 16$, and $(8, 8)$ when $p = 32$.
    \end{itemize}
\end{itemize}

We apply BSTREM to each synthetic dataset, assuming that the structural dimensions are known.
The hyperparameters are specified according to the recommendations in Section~\ref{subsec:hyper},
and posterior samples are generated using the Metropolis-within-Gibbs algorithm described in Section~\ref{subsec:mwg}.
The first 5,000 samples are discarded as burn-in, and the subsequent 10,000 samples are retained for inference. 
The four competing models are fitted using similar procedures. 
The only exception is the Bayesian predictor envelope model, for which we retain one out of every five posterior samples to reduce storage requirements, as saving all posterior samples would require excessive storage. 

Figure~\ref{fig:recovery} displays the estimated coefficient matrices $\hat B$ for the four signal shapes under variance Model~I, based on a single dataset with $n = 500$ and $p = 32$. BSTREM successfully recovers the location, extent, and sharp boundaries of all four signals, with estimated coefficients nearly uniform over the background. PEM can also recover the signal shapes, achieving performance comparable to that of BSTREM, although its computational time is substantially longer. In contrast, BLR fails to recover the underlying structure, since estimating the coefficients without structural constraints is extremely challenging when $n = 500 < p^2 = 1024$. The CP3 and CPu estimates capture the general shapes of the square and cross, but their estimates are noisy and perform poorly for the disk and triangle. The triangle is also the most challenging case for BSTREM, yielding a slightly fainter and blurrier estimate than the other shapes.


To systematically compare the performance of the different models, 
we focus on the estimation and inference of $B$ and $\sigma^2$ based on 200 replicated datasets. 
We evaluate the performance using the following criteria: 
\begin{itemize}
\item 
{\em Point estimation}.
The point estimates are given by the posterior means. 
Estimation accuracy is assessed using the following error measures:
\begin{align*}
 D(\hat{B}, B)= \|\hat{B} - B \|_F,
 \qquad
 D(\hat{\sigma}^2, \sigma^2) = | \log \hat{\sigma}^2-\log\sigma^2 |,
\end{align*}
where $\|\cdot\|_F$ denotes the Frobenius norm. 
We measure the error in estimating $\sigma^2$ on the log scale because $\sigma^2$ is positive and the true value is 1. 
On the original scale, the absolute error from underestimating $\sigma^2$ is bounded above by $\sigma^2$,
whereas the error from overestimating it is unbounded. Using the log scale treats relative overestimation and underestimation symmetrically. 

\item 
{\em Prediction}.
We compute the mean squared prediction error (MSPE) on an independent test set whose sample size matches that of the training set.

\item 
{\em Interval estimation}.
We construct $95\%$ highest posterior density (HPD) intervals for $\sigma^2$ and each entry of $B$. 
We evaluate their performance in terms of empirical coverage probabilities and interval lengths.

\item 
{\em Sampling efficiency}.
We use the effective sample size (ESS) of the posterior draws to assess the sampling efficiency of the different methods, computed with the \texttt{coda} package. For $\sigma^2$ we compute the ESS of its draws. For $B$ we compute the ESS of two entries tracked in every replicate, one in the signal region and one in the background region, and average the two.
\end{itemize}

Table~\ref{table:accuracy_log_p16_n500} compares the estimation and prediction performance of BSTREM with those of competing methods across three variance models and four signal shapes for $n = 500$ and $p = 16$. 
Specifically, we evaluate the estimation errors for $B$ and $\sigma^2$ (on the log-scale) and
MSPE based on an independent test dataset.  
Across different signal shapes, BSTREM generally achieves the smallest estimation errors for $B$ under Models I and III. For $\sigma^2$, BSTREM and PEM have the smallest estimation errors in all Model I shapes and three of the Model III shapes (the exception is the square, where CPu is better). Although PEM sometimes performs equally well or slightly better, its estimation errors are generally comparable to those of BSTREM. 
Under Model II, CPu typically achieves the smallest estimation errors.  
Recall that Model I is designed to favor BSTREM, Model II is designed to favor CP3 and CPu, and Model III is intended to provide a neutral setting. The observed estimation results are therefore largely consistent with the expected performance of these methods. 
In terms of MSPE, CP3 and CPu can outperform both BSTREM and PEM under Models II and III, except for the triangle-shaped signal under Model III. However, their performance is inferior under Model I. 

Table~\ref{table:accuracy_log_p32_n500} is analogous to Table~\ref{table:accuracy_log_p16_n500}, but with $p = 32$. 
The results for PEM are unavailable because its computational cost is prohibitive: although PEM could be fitted to the single dataset shown in Figure~\ref{fig:recovery}, repeating the fit over 200 replicated datasets could not be completed within a reasonable time.
This table conveys a similar message, where the only difference is that BSTREM outperforms CP3 and CPu in estimation error for all signal shapes, and for three out of four shapes in prediction error under the neutral setting (Model III).
Overall, the results in both tables suggest that the methods designed to perform well under specific settings generally achieve the best estimation accuracy in those settings. Under the neutral setting (Model III), BSTREM tends to provide better estimation accuracy, whereas CP3 and CPu tend to achieve better prediction performance when $p = 16$. However, this advantage shifts to BSTREM when $p = 32$.





\begin{table}[htbp]
\centering
\footnotesize
\caption{Performance comparison for $n = 500$ and $p = 16$ (standard error in parentheses).}
\label{table:accuracy_log_p16_n500}
\begin{tabular}{llrrrrr}
\toprule
Shape & Model & BLR & PEM & CP3 & CPu & BSTREM \\
\midrule
\multicolumn{7}{c}{Estimation error of $B$, $\|\hat B - B\|_F$} \\
\midrule
Square & I & 84.4 (0.38) & 0.274 (0.0072) & 20.1 (0.32) & 4.98 (0.061) & \textbf{0.103 (0.0086)} \\
 & II & 1.03 (0.0044) & 1.58 (0.013) & 0.428 (0.003) & \textbf{0.369 (0.0025)} & 0.665 (0.016) \\
 & III & 112 (0.67) & \textbf{5.3 (0.033)} & 352 (12) & 216 (7.8) & 5.32 (0.033) \\
Cross & I & 78.5 (0.39) & 0.295 (0.0047) & 6.37 (0.083) & 6.37 (0.083) & \textbf{0.137 (0.0021)} \\
 & II & 1.03 (0.0044) & 1.58 (0.013) & \textbf{0.461 (0.0031)} & \textbf{0.461 (0.0031)} & 0.716 (0.01) \\
 & III & 112 (0.67) & \textbf{5.59 (0.053)} & 355 (12) & 355 (12) & \textbf{5.59 (0.053)} \\
Disk & I & 78.6 (0.37) & 0.314 (0.0071) & 5.98 (0.063) & 5.98 (0.063) & \textbf{0.145 (0.0064)} \\
 & II & 1.03 (0.0044) & 1.56 (0.013) & \textbf{0.461 (0.0027)} & \textbf{0.461 (0.0027)} & 0.773 (0.016) \\
 & III & 112 (0.67) & \textbf{5.73 (0.053)} & 353 (12) & 353 (12) & \textbf{5.73 (0.052)} \\
Triangle & I & 72.9 (0.37) & 0.298 (0.0029) & 7.98 (0.089) & 7.14 (0.078) & \textbf{0.183 (0.0022)} \\
 & II & 1.03 (0.0044) & 1.48 (0.011) & 1.01 (0.0028) & \textbf{0.54 (0.0029)} & 0.706 (0.013) \\
 & III & 112 (0.67) & 6.46 (0.081) & 362 (13) & 536 (19) & \textbf{6.45 (0.081)} \\
\midrule
\multicolumn{7}{c}{Estimation error of $\sigma^2$ on the log scale, $|\log\hat\sigma^2 - \log\sigma^2|$} \\
\midrule
Square & I & 0.7 (0.0063) & \textbf{0.0522 (0.0027)} & 0.251 (0.005) & 0.136 (0.0047) & 0.0551 (0.0037) \\
 & II & 0.732 (0.0065) & 0.354 (0.011) & 0.25 (0.0049) & \textbf{0.134 (0.0045)} & 0.264 (0.015) \\
 & III & 0.531 (0.0059) & 0.245 (0.006) & 0.264 (0.005) & \textbf{0.171 (0.0048)} & 0.249 (0.006) \\
Cross & I & 0.705 (0.0063) & 0.054 (0.0029) & 0.208 (0.0048) & 0.208 (0.0048) & \textbf{0.0534 (0.0029)} \\
 & II & 0.732 (0.0065) & 0.368 (0.01) & \textbf{0.204 (0.0046)} & \textbf{0.204 (0.0046)} & 0.233 (0.01) \\
 & III & 0.531 (0.0059) & \textbf{0.119 (0.0046)} & 0.264 (0.005) & 0.264 (0.005) & 0.121 (0.0046) \\
Disk & I & 0.705 (0.0063) & \textbf{0.0538 (0.0029)} & 0.206 (0.0048) & 0.206 (0.0048) & 0.0562 (0.0037) \\
 & II & 0.732 (0.0065) & 0.348 (0.011) & \textbf{0.203 (0.0048)} & \textbf{0.203 (0.0048)} & 0.277 (0.015) \\
 & III & 0.531 (0.0059) & \textbf{0.133 (0.005)} & 0.265 (0.005) & 0.265 (0.005) & 0.135 (0.005) \\
Triangle & I & 0.708 (0.0063) & 0.0594 (0.0032) & 0.291 (0.0046) & 0.28 (0.0052) & \textbf{0.058 (0.0031)} \\
 & II & 0.732 (0.0065) & 0.338 (0.0099) & 0.298 (0.0044) & 0.274 (0.0049) & \textbf{0.152 (0.011)} \\
 & III & 0.531 (0.0059) & \textbf{0.0558 (0.003)} & 0.265 (0.005) & 0.349 (0.0052) & 0.056 (0.003) \\
\midrule
\multicolumn{7}{c}{Prediction MSE (independent test set)} \\
\midrule
Square & I & 1.95 (0.011) & \textbf{1.01 (0.0047)} & 1.18 (0.0058) & 1.14 (0.0053) & \textbf{1.01 (0.0058)} \\
 & II & 2.07 (0.013) & 3.52 (0.045) & 1.19 (0.0061) & \textbf{1.14 (0.0056)} & 1.49 (0.023) \\
 & III & 1.63 (0.0086) & 1.31 (0.0072) & 1.15 (0.0058) & \textbf{1.11 (0.0055)} & 1.32 (0.0073) \\
Cross & I & 1.96 (0.012) & \textbf{1.02 (0.0047)} & 1.21 (0.0058) & 1.21 (0.0058) & \textbf{1.02 (0.0047)} \\
 & II & 2.07 (0.013) & 3.48 (0.045) & \textbf{1.21 (0.0061)} & \textbf{1.21 (0.0061)} & 1.53 (0.015) \\
 & III & 1.63 (0.0086) & 1.18 (0.0054) & \textbf{1.15 (0.0059)} & \textbf{1.15 (0.0059)} & 1.18 (0.0054) \\
Disk & I & 1.96 (0.012) & \textbf{1.02 (0.0047)} & 1.21 (0.0058) & 1.21 (0.0058) & \textbf{1.02 (0.0061)} \\
 & II & 2.07 (0.013) & 3.43 (0.043) & \textbf{1.21 (0.0061)} & \textbf{1.21 (0.0061)} & 1.65 (0.027) \\
 & III & 1.63 (0.0086) & 1.2 (0.006) & \textbf{1.15 (0.0058)} & \textbf{1.15 (0.0058)} & 1.2 (0.006) \\
Triangle & I & 1.98 (0.012) & \textbf{1.03 (0.0049)} & 2.02 (0.011) & 1.29 (0.0065) & \textbf{1.03 (0.0049)} \\
 & II & 2.07 (0.013) & 3.22 (0.034) & 2.03 (0.011) & \textbf{1.3 (0.0064)} & 1.54 (0.023) \\
 & III & 1.63 (0.0086) & \textbf{1.11 (0.0053)} & 1.15 (0.0058) & 1.19 (0.006) & \textbf{1.11 (0.0053)} \\
\bottomrule
\end{tabular}
\end{table}

\begin{table}[H]
\centering
\small
\caption{Performance comparison for $n = 500$ and $p = 32$ (standard error in parentheses).}
\label{table:accuracy_log_p32_n500}
\begin{tabular}{llrrrr}
\toprule
Shape & Model & BLR & CP3 & CPu & BSTREM \\
\midrule
\multicolumn{6}{c}{Estimation error of $B$, $\|\hat B - B\|_F$} \\
\midrule
Square & I & 82.3 (0.26) & 40.5 (0.46) & 7.25 (0.064) & \textbf{0.118 (0.0017)} \\
 & II & 8.91 (0.013) & 0.749 (0.0045) & \textbf{0.579 (0.0026)} & 1.88 (0.0095) \\
 & III & 143 (0.55) & 669 (17) & 411 (13) & \textbf{10.4 (0.039)} \\
Cross & I & 75.8 (0.26) & 10.1 (0.08) & 10.1 (0.08) & \textbf{0.175 (0.017)} \\
 & II & 7.95 (0.011) & \textbf{0.772 (0.0036)} & \textbf{0.772 (0.0036)} & 1.7 (0.0052) \\
 & III & 142 (0.55) & 669 (16) & 669 (16) & \textbf{10.6 (0.066)} \\
Disk & I & 62.1 (0.22) & 27.7 (0.32) & 24.1 (0.29) & \textbf{0.472 (0.049)} \\
 & II & 8.2 (0.012) & 2.27 (0.0064) & \textbf{1.28 (0.0069)} & 2.93 (0.018) \\
 & III & 143 (0.55) & 665 (17) & 1223 (23) & \textbf{13.7 (0.1)} \\
Triangle & I & 38 (0.2) & 44.3 (0.58) & 324 (5.4) & \textbf{1.17 (0.076)} \\
 & II & 7.48 (0.011) & \textbf{3.37 (0.0094)} & 6.42 (0.057) & 3.62 (0.015) \\
 & III & 142 (0.55) & 674 (17) & 1232 (13) & \textbf{21.6 (0.15)} \\
\midrule
\multicolumn{6}{c}{Estimation error of $\sigma^2$ on the log scale, $|\log\hat\sigma^2 - \log\sigma^2|$} \\
\midrule
Square & I & 4.24 (0.0062) & 0.62 (0.0054) & 0.285 (0.0054) & \textbf{0.0521 (0.0029)} \\
 & II & 8.77 (0.0031) & 0.624 (0.006) & \textbf{0.284 (0.0054)} & 1.33 (0.011) \\
 & III & 3.03 (0.0082) & 0.73 (0.0059) & 0.411 (0.0054) & \textbf{0.336 (0.0048)} \\
Cross & I & 4.41 (0.0069) & 0.465 (0.0058) & 0.465 (0.0058) & \textbf{0.0618 (0.0068)} \\
 & II & 8.99 (0.0029) & \textbf{0.466 (0.0062)} & \textbf{0.466 (0.0062)} & 1.01 (0.0078) \\
 & III & 3.03 (0.0082) & 0.727 (0.0059) & 0.727 (0.0059) & \textbf{0.33 (0.0052)} \\
Disk & I & 4.8 (0.0071) & 0.826 (0.0056) & 0.955 (0.0064) & \textbf{0.099 (0.013)} \\
 & II & 8.93 (0.0031) & \textbf{0.824 (0.0057)} & 0.955 (0.007) & 1.64 (0.014) \\
 & III & 3.03 (0.0082) & 0.729 (0.0059) & 1.61 (0.0061) & \textbf{0.192 (0.0049)} \\
Triangle & I & 5.76 (0.0097) & 1.48 (0.0055) & 3.34 (0.015) & \textbf{0.2 (0.015)} \\
 & II & 9.11 (0.003) & 1.49 (0.0056) & 3.37 (0.016) & \textbf{1.42 (0.011)} \\
 & III & 3.03 (0.0083) & 0.729 (0.006) & 3.84 (0.0075) & \textbf{0.0727 (0.0037)} \\
\midrule
\multicolumn{6}{c}{Prediction MSE (independent test set)} \\
\midrule
Square & I & 2.21 (0.013) & 1.55 (0.0091) & 1.33 (0.0063) & \textbf{1.01 (0.0049)} \\
 & II & 80.7 (0.48) & 1.57 (0.0096) & \textbf{1.34 (0.0069)} & 4.55 (0.037) \\
 & III & 3.27 (0.02) & 1.49 (0.009) & \textbf{1.28 (0.0068)} & 1.43 (0.0067) \\
Cross & I & 2.46 (0.015) & 1.59 (0.0083) & 1.59 (0.0083) & \textbf{1.03 (0.013)} \\
 & II & 64.6 (0.34) & \textbf{1.6 (0.0093)} & \textbf{1.6 (0.0093)} & 3.9 (0.024) \\
 & III & 3.27 (0.02) & 1.5 (0.0094) & 1.5 (0.0094) & \textbf{1.47 (0.0074)} \\
Disk & I & 3.16 (0.022) & 6.1 (0.037) & 2.55 (0.021) & \textbf{1.14 (0.027)} \\
 & II & 68.6 (0.39) & 6.14 (0.041) & \textbf{2.63 (0.022)} & 9.72 (0.12) \\
 & III & 3.27 (0.02) & 1.49 (0.0092) & 2.6 (0.022) & \textbf{1.36 (0.007)} \\
Triangle & I & 5.64 (0.045) & 12.2 (0.09) & 36 (0.8) & \textbf{1.38 (0.041)} \\
 & II & 57 (0.3) & \textbf{12.4 (0.09)} & 42.8 (0.77) & 14.1 (0.12) \\
 & III & 3.27 (0.02) & 1.5 (0.0091) & 6.05 (0.059) & \textbf{1.4 (0.0076)} \\
\bottomrule
\end{tabular}
\end{table}

\begin{figure}[htbp]
\centering
\includegraphics[width=0.8\textwidth]{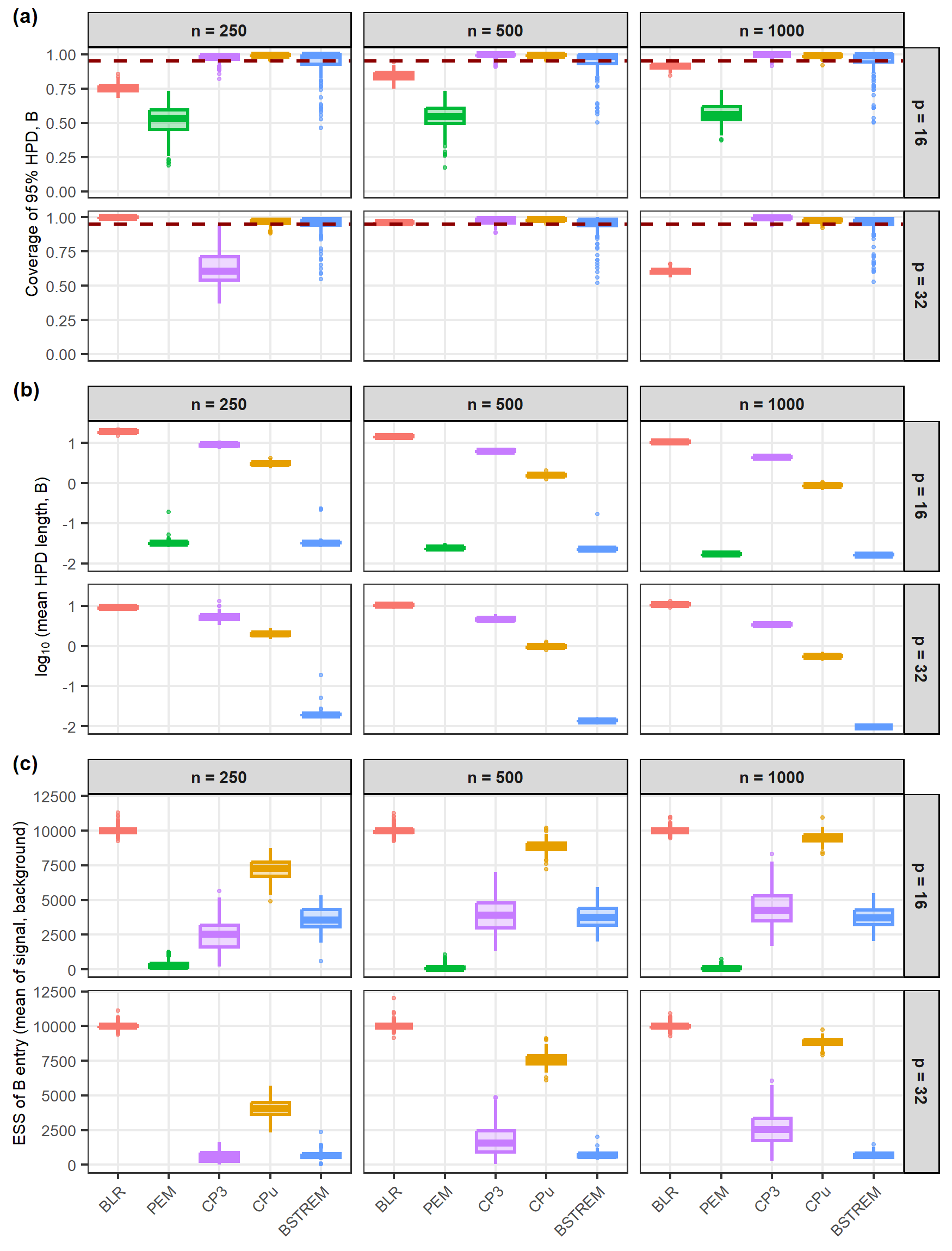}
\caption{Performance of interval estimation and sampling efficiency for $B$ across different models under variance Model~I with a square signal. 
The panels show 
(a) the empirical coverage of the 95\% HPD intervals, with a dashed line indicating the nominal coverage level of 0.95;
(b) the HPD interval length on the $\log_{10}$-scale; and 
(c) the effective sample size (ESS), computed with the \texttt{coda} package, for two entries of $B$ tracked in every replicate (one in the signal region and one in the background region), averaged.
Coverage and interval length are averaged over the entries of $B$ within each replicate; the ESS is for the two tracked entries only. Each boxplot summarizes 200 replicates.
The rows correspond to different predictor dimensions, and the columns correspond to different sample sizes.
PEM was not run for $p = 32$, and its draws were thinned by a factor of five.}

\label{fig:modI-B}
\end{figure}

Figure \ref{fig:modI-B} compares the interval estimation and mixing performance for $B$ across different models, sample sizes, and predictor dimensions under Model~I with a square signal. 
All results are based on 200 simulation replicates. 
The empirical coverage probabilities of the 95\% HPD intervals produced by BSTREM, CP3, and CPu are close to the nominal coverage level of 95\% (with the exception of CP3 for $p=32$, $n=250$), whereas PEM exhibits substantially lower coverage. The coverage of BLR varies considerably across settings, ranging from about 0.6 to 1. In terms of interval length, BSTREM generally produces the shortest intervals.
PEM performs similarly when $p = 16$, but results for $p = 32$ are unavailable because the computing cost is too high to obtain results within a reasonable time. 
BLR, CP3, and CPu produce substantially wider intervals. Regarding sampling efficiency, BLR performs best because its posterior samples can be drawn independently, followed by CPu. BSTREM has an ESS comparable to that of CP3 when $p = 16$, but it declines to roughly 700 when $p = 32$, indicating that mixing worsens as $p$ increases. PEM has by far the lowest ESS, although this is partly due to its draws being thinned by a factor of five, giving a maximum ESS of 2,000.


\begin{figure}[htbp]
\centering
\includegraphics[width=0.8\textwidth]{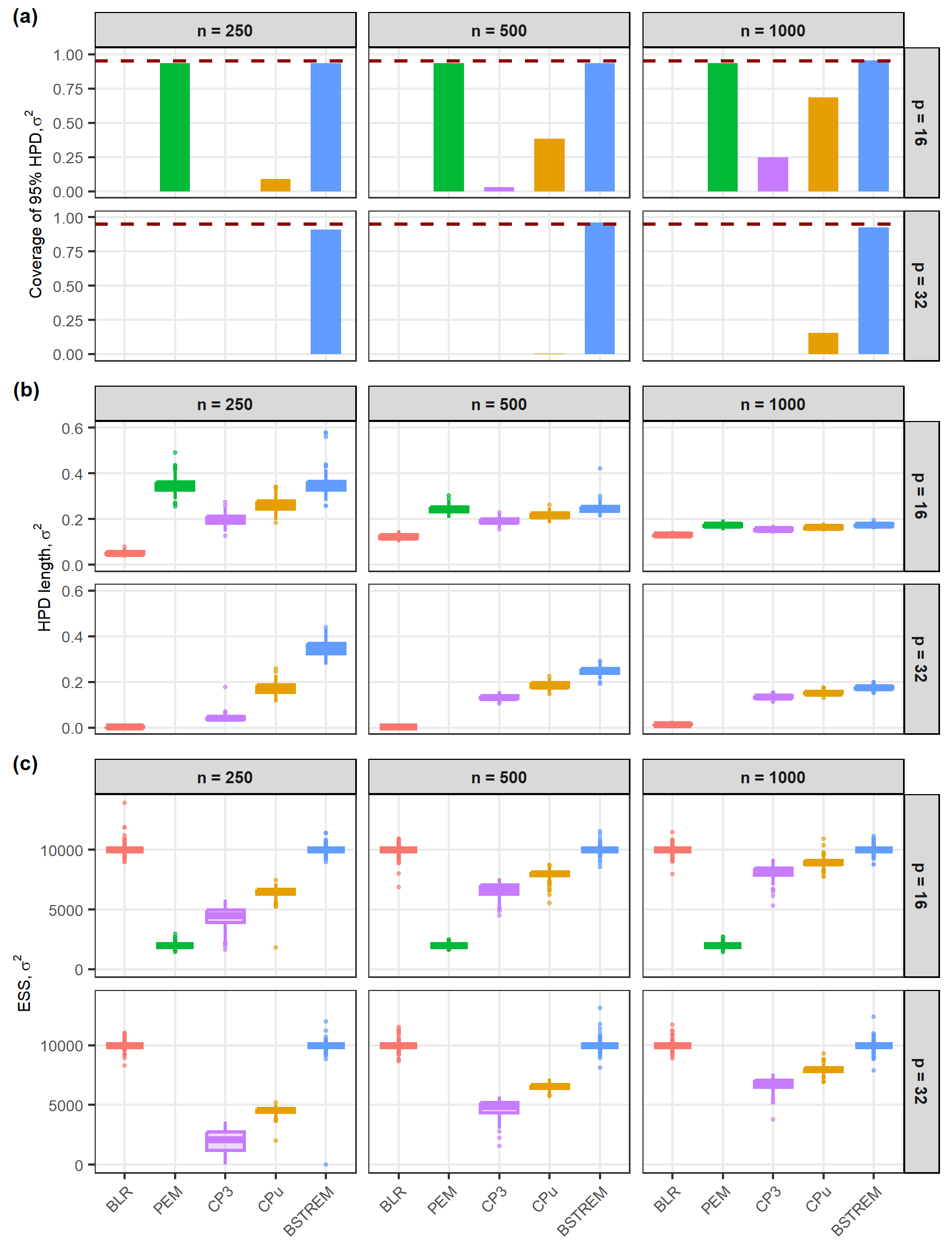}
\caption{Performance of interval estimation and sampling efficiency for $\sigma^2$ across different models under variance Model~I with a square signal. 
The panels show 
(a) the empirical coverage of the 95\% HPD intervals (the proportion of the 200 replicates whose interval contains the true value), with a dashed line indicating the nominal coverage level of 0.95;
(b) the HPD interval length; and 
(c) the effective sample size (ESS), computed with the \texttt{coda} package, where each boxplot summarizes 200 replicates.
The rows correspond to different predictor dimensions, and the columns correspond to different sample sizes.
PEM was not run for $p = 32$, and its draws were thinned by a factor of five.}

\label{fig:modI-sigma2}
\end{figure}

Figure \ref{fig:modI-sigma2} compares the interval estimation and mixing performance for $\sigma^2$ across different models, sample sizes, and predictor dimensions under Model~I with a square signal. 
All results are based on 200 simulation replicates. 
The empirical coverage of the 95\% HPD intervals produced by BSTREM remains close to the nominal 95\% level across all scenarios. PEM exhibits similar performance when $p = 16$, but results for $p = 32$ are unavailable because the computing cost is too high to obtain results within a reasonable time. 
In contrast, BLR achieves nearly zero empirical coverage, which reflects the difficulty of fitting data of this dimensionality without imposing structural constraints. 
The empirical coverage rates of CP3 and CPu are at most 70\%, substantially below the nominal level.
Their coverage generally improves as $n$ increases, but deteriorates as $p$ increases.
When $p = 32$, their empirical coverage rates are nearly zero in most scenarios. 
Regarding HPD interval length, BSTREM and PEM exhibit similar performance, with both producing wider intervals than BLR, CP3, and CPu. These differences diminish as $n$ increases.
Overall, BSTREM and PEM provide more reliable interval estimation, with empirical coverage rates close to the nominal values. 
In terms of sampling efficiency, BLR and BSTREM achieve the largest effective sample sizes (ESSs), followed by CP3 and CPu, while PEM has the smallest ESS.
In BSTREM, $\sigma^2$ is not involved in the envelope structure, which allows it to be sampled with low autocorrelation and achieve an ESS comparable to that of BLR.

\subsection{Determining structural dimension}
\label{subsection:ex-dim}


This subsection evaluates model selection using BIC as discussed in Section \ref{subsection:determinedimension}.
We generate 200 synthetic datasets using the procedure described in Section~\ref{subsection:simulation},
focusing on the square and triangle signal shapes with $p_1 = p_2 = p = 16$ and sample size $n\in \{250, 500, 1000\}$. 
The true structural dimensions are $u_1 = u_2 = u = 2$ for the square signal 
and $u_1 = u_2 = u = 4$ for the triangle signal.

For each synthetic dataset, we fit BSTREM with different values of $u$:
$u = 1,2,3,4$ for the square signal and $u=2,3,4,5,6$ for the triangle signal. 
For simplicity,  we assume $u_1 = u_2 = u$ in this simulation study. 
In practice, however, $u_1$ and $u_2$ should be varied independently to allow for different structural dimensions along the two tensor modes. We then compute the corresponding BIC values. 
Table \ref{table:dimension-selection} reports the proportion of the 200 datasets for which each value of $u$ is selected.

\begin{table}[htbp]
    \centering
    \caption{Proportion of times each structural dimension is selected by BIC under Model~I with $p=16$. The true dimensions, $u=2$ for the square, and $u=4$ for the triangle, are shown in bold.}
    \label{table:dimension-selection}
    \begin{tabular}{llcccccc}
        \toprule
        & & \multicolumn{6}{c}{Selected envelope dimension} \\
        \cmidrule(lr){3-8}
        Signal & $n$ & $u=1$ & $u=2$ & $u=3$ & $u=4$ & $u=5$ & $u=6$ \\
        \midrule
        \multirow{3}{*}{Square} & 250 & 0.000 & \bf{0.950} & 0.050 & 0.000 & -- & -- \\
         & 500 & 0.000 & \bf{0.985} & 0.015 & 0.000 & -- & -- \\
         & 1000 & 0.000 & \bf{0.990} & 0.010 & 0.000 & -- & -- \\
        \midrule
        \multirow{3}{*}{Triangle} & 250 & -- & 0.000 & 0.005 & \bf{0.940} & 0.055 & 0.000 \\
         & 500 & -- & 0.000 & 0.000 & \bf{0.975} & 0.025 & 0.000 \\
         & 1000 & -- & 0.000 & 0.000 & \bf{0.995} & 0.000 & 0.005 \\
        \bottomrule
    \end{tabular}
\end{table}

BIC selects the correct structural dimension with high probability across all scenarios, 
and its performance further improves as the sample size increases. When BIC selects an incorrect dimension, it typically overestimates or underestimates the structural dimension by one. 



\section{Real Data Analysis}
\label{sec:real-data}

This section demonstrates the application of BSTREM through the analysis of a real-world dataset from the Osteoarthritis Initiative (OAI), a multi-center longitudinal study \citep{peterfy2008osteoarthritis}. 
The objective is to investigate the associations of patients' knee pain and functional limitations with their mental and physical well-being, measured longitudinally, while quantifying the uncertainty associated with these associations.

\subsection{Data description}
\label{sec:dat-descrip}

The Osteoarthritis Initiative (OAI) cohort study is a longitudinal observational study that primarily focuses on the development and progression of knee osteoarthritis (OA). The study consists of 4,796 participants spread over four different recruitment centers. Participants include men and women between the ages of 45 and 79 who either have or are at risk of developing knee osteoarthritis.

Each patient was evaluated at a baseline visit, followed by one visit every year for four years. At every visit, the same questions were asked, surveys were administered, physical measurements were recorded, performance metrics were evaluated, and MRIs and X-rays were performed.

The response of interest is the month-48 Knee injury and Osteoarthritis Outcome Score (KOOS) for Function in Sport and Recreation. The KOOS is a self-administered, patient-reported survey; researchers then convert raw survey answers to scores ranging from zero to 100 \citep{roos1998knee}. Lower scores indicate higher levels of knee pain, stiffness, and functional limitations. The predictors are 20 measurements recorded at each of the five visits (baseline and months 12, 24, 36 and 48): 
age and body mass index, 
diabetes status and knee-pain medication use, 
the radiographic Kellgren–Lawrence grade, 
clinical measurements and performance tests (weight, blood pressure, and walking and chair-stand tests), 
and questionnaire-based scores of depressive symptoms (CES-D), 
health status (SF-12 physical and mental summaries), and physical activity (PASE). 
Each participant therefore contributes a $5 \times 20$ predictor matrix. Sex and the baseline visit KOOS score are included as covariates. Descriptions of all variables are provided in Table~\ref{table:oai_features}.

We start with the 4,796 participants enrolled in the Osteoarthritis Initiative. We restrict to those with a KOOS score recorded at all five visits, which leaves 1,630 participants. For each, we construct a $5 \times 20$ predictor matrix (five annual visits by 20 variables). We then exclude any participant whose matrix has a missing entry, leaving 1,056 participants. Each of the 20 variables is standardized using the mean and standard deviation computed over all participants and all five visits, so that a variable is measured in the same units at every visit and coefficients at different visits are directly comparable.

\begin{table}[t]
\centering
\caption{List of the 20 predictor variables.}
\label{table:oai_features}
\begin{tabular}{lp{9cm}l}
\toprule
Name & Description & Unit \\
\midrule
Age & Age at the visit & years \\
BMI & Body mass index & kg/m$^2$ \\
Diabetes & Has diabetes & indicator \\
KL & Kellgren--Lawrence grade of radiographic knee osteoarthritis (worse of the two knees) & grade 0--4 \\
Medication & Used medication for knee pain, aching or stiffness on more than half the days of a month in the past 12 months & indicator \\
Weight & Body weight & kg \\
BP\_systolic & Systolic blood pressure & mm Hg \\
BP\_diastolic & Diastolic blood pressure & mm Hg \\
Walk20m\_pace & Walking speed over 20 meters & m/s \\
ChairStand\_pace & Speed of the repeated chair stands & stands/s \\
ChairStand\_time1 & Time to complete the repeated chair stands, trial 1 & s \\
ChairStand\_time2 & Time to complete the repeated chair stands, trial 2 & s \\
Walk20m\_steps1 & Number of steps in the 20-meter walk, trial 1 & count \\
Walk20m\_steps2 & Number of steps in the 20-meter walk, trial 2 & count \\
Walk20m\_time1 & Time to complete the 20-meter walk, trial 1 & s \\
Walk20m\_time2 & Time to complete the 20-meter walk, trial 2 & s \\
CESD & CES-D depression score (higher = more depressive symptoms) & score, 0--60 \\
PCS & SF-12 physical component summary (higher = better) & norm-based score \\
MCS & SF-12 mental component summary (higher = better) & norm-based score \\
PASE & Physical Activity Scale for the Elderly score (higher = more active) & score \\
\bottomrule
\end{tabular}
\end{table}



\subsection{Results}
\label{sec:real-data-results}

We analyze the cleaned dataset using BSTREM and the four competing methods described in Section~\ref{subsection:simulation}. Because the true rank of the coefficient tensor is unknown, we set the rank to 5 for CPu and refer to this method as CP5 instead.


The first step is to select the structural dimensions for BSTREM. The tensor-valued predictor has dimensions $5\times 20$, so the structural dimensions satisfy $1 \leq u_1 \leq 5$ and $1 \leq u_2 \leq 20$. 
We consider a grid of candidate values with $u_1 \in \{1, \ldots, 5\}$ and $u_2 \in \{1, \ldots, 8\}$. 
For each combination of $(u_1, u_2)$, we fit BSTREM and draw 300,000 posterior samples, discarding the first 50,000 samples as burn-in and retaining every 50th sample thereafter.   
Table~\ref{table:oai_scan_bic} reports the BIC values across the grid of candidate structural dimensions.
The model with structural dimensions $u_1 = 2$ and $u_2=1$ achieves the smallest values for BIC. Therefore, we proceed with $(u_1,u_2)=(2,1)$ for BSTREM and $u_1u_2=2$ for PEM.

\begin{table}[htbp]
\centering
\small
\caption{BIC values for candidate structural dimensions in BSTREM.}
\label{table:oai_scan_bic}
\begin{tabular}{lrrrrrrrr}
\toprule
$u_1 \backslash u_2$ & 1 & 2 & 3 & 4 & 5 & 6 & 7 & 8 \\
\midrule
1 & 167,931.4 & 167,979.7 & 167,965.0 & 167,971.6 & 167,919.9 & 167,920.1 & 167,927.3 & 167,935.3 \\
2 & \textbf{167,897.5} & 167,972.5 & 167,976.4 & 167,965.4 & 167,917.9 & 167,928.2 & 167,934.2 & 167,944.0 \\
3 & 167,911.4 & 167,977.0 & 167,981.3 & 167,998.0 & 167,942.9 & 167,963.5 & 167,974.0 & 167,991.6 \\
4 & 167,908.0 & 167,983.8 & 167,981.7 & 168,010.9 & 167,962.5 & 167,979.5 & 168,010.9 & 168,037.7 \\
5 & 167,909.3 & 167,995.2 & 168,008.1 & 168,018.2 & 167,979.3 & 168,019.4 & 168,048.0 & 168,072.5 \\
\bottomrule
\end{tabular}
\end{table}

\begin{figure}[t]
\centering
\includegraphics[width=\textwidth]{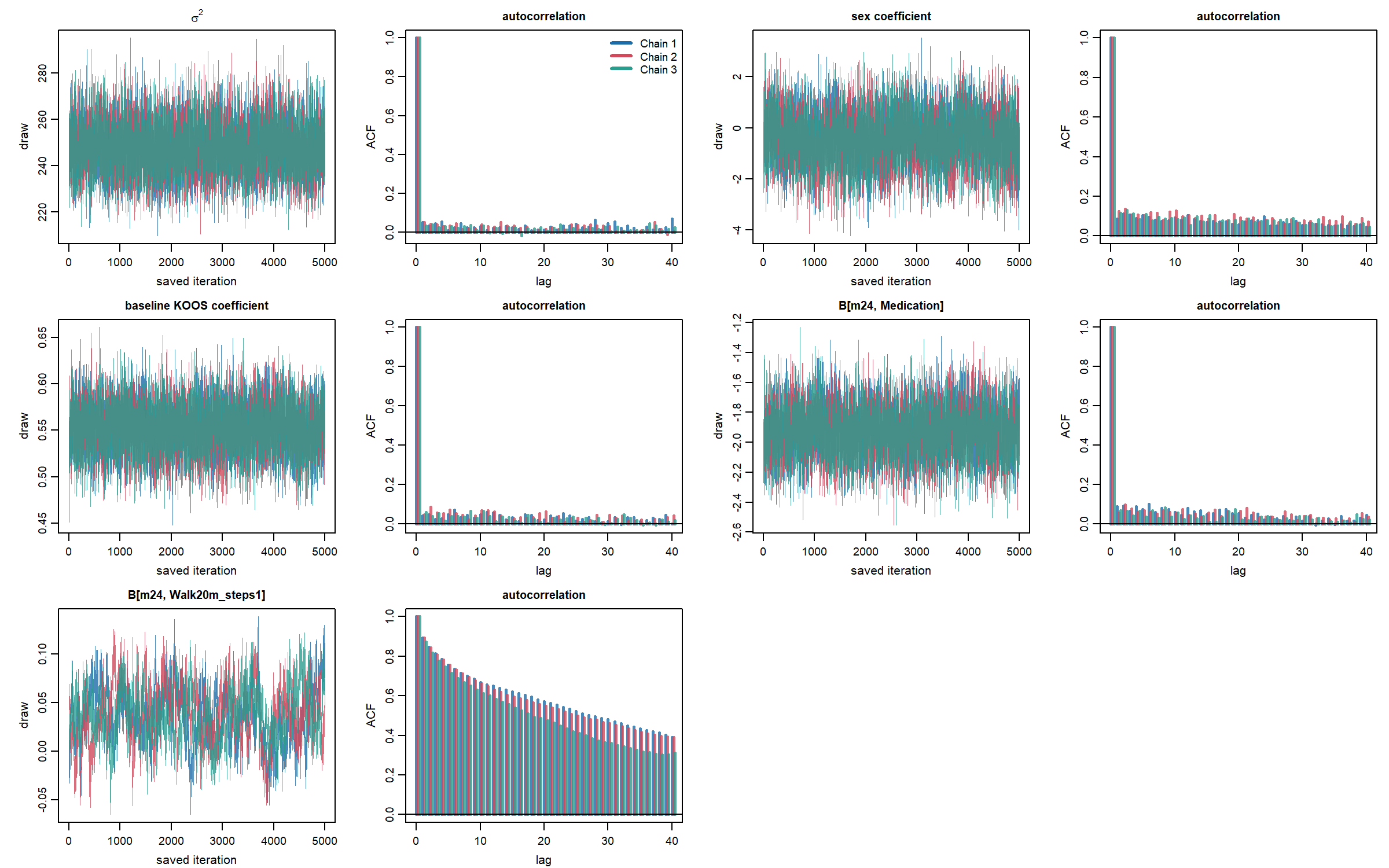}
\caption{Trace and autocorrelation function (ACF) plots for $\sigma^2$, baseline and sex coefficients, $B$[m24, Walk20m\_steps1], and $B$[m24, Medication]. Different colors represent three chains run with different random seeds.}
\label{fig:real-data-trace}
\end{figure}

We then fit BSTREM with $u_1 = 2$ and $u_2=1$ to the full dataset of 1,056 observations to assess convergence. We used three different random seeds and the same settings as before: 300,000 iterations, a burn-in period of 50,000 iterations, and retention of every 50th iteration. Figure~\ref{fig:real-data-trace} presents the trace and autocorrelation function (ACF) plots for $\sigma^2$, the covariates sex and baseline KOOS, and two entries of $B$: one where the HPD interval does not include 0 ($B$[m24, Medication]), and one where the HPD interval does include 0 ($B$[m24, Walk20m\_steps1]).
For $\sigma^2$, the sex and baseline covariates, and $B$[m24, Medication], the trace plots from the three chains overlap, and the ACFs decay rapidly. The chains mix more slowly for $B$[m24, Walk20m\_steps1]. This pattern is seen more generally in the trace and ACF plots for all 100 entries of $B$, where stronger signals tend to mix more efficiently, whereas weaker signals tend to mix more slowly.

To evaluate inference, we fitted each method to the full dataset of 1,056 participants using three chains. For every method, the coefficient matrix $B$ was reconstructed from the model parameters at each retained draw, and all inference is based on these posterior draws of $B$. We compared 95\% HPD intervals of the 100 entries of $B$, summarizing the median interval length. Additionally, we provide the posterior mean of $B$ from BSTREM, and interpret it together with the 95\% HPD intervals to identify which variables, at which visits, are associated with the response.

\begin{table}[htbp]
\centering
\small
\caption{Summary of the lengths of the 95\% highest posterior density (HPD) intervals of the 100 coefficients of $B$.}
\label{table:real_HPD}
\begin{tabular}{lrr}
\toprule
Method & Median length & Mean length \\
\midrule
BLR & 6.306 & 63.852 \\
CP3 & 2.805 & 2.924 \\
CP5 & 3.606 & 3.586 \\
PEM ($u=2$) & 0.165 & 0.208 \\
BSTREM $(2,1)$ & 0.149 & 0.219 \\
\bottomrule
\end{tabular}
\end{table}

Table~\ref{table:real_HPD} compares lengths of the 95\% HPD intervals of the 100 entries of $B$. BSTREM and PEM produce by far the shortest intervals, with median lengths of 0.149 and 0.165, respectively. The BSTREM intervals are about 19 times shorter than CP3, 24 times shorter than CP5, and 42 times shorter than BLR. BSTREM has the shortest median length, whereas PEM has a slightly smaller mean length, so the two methods are comparable in this respect, though BSTREM has a substantial advantage in computational efficiency. Each method's mean and median lengths are close except for BLR, where the mean is roughly ten times larger than the median. This indicates that a small number of BLR entries have extremely wide intervals. This is likely due to the fact that some predictors are nearly collinear (e.g., weight and BMI and walking time and walking pace), and the model imposes no structure on $B$, which can cause unstable coefficient estimates.

Because the true coefficients are unknown, interval lengths alone do not establish that the interval is reliable. However, in the simulation study, the BSTREM intervals for $B$ consistently had coverage close to the nominal level, whereas PEM's coverage was substantially lower. Moreover, these real data results parallel the simulation results under covariance Model III, wherein BSTREM and PEM typically had the smallest estimation error of $B$, whereas CP regression typically predicted slightly better when $p=16$.

Table~\ref{table:B_heatmap} displays the posterior mean of $B$, computed as the average of $B^{(t)} = \Gamma_1^{(t)} \eta^{(t)} \Gamma_2^{(t)\top}$ over the 15,000 retained posterior draws (5,000 from each of three independent chains). Cells are shaded according to the direction of the estimated coefficient and whether the 95\% HPD interval excludes zero. Specifically, negative coefficients are shaded red and positive coefficients are shaded blue when their corresponding HPD intervals exclude zero, while coefficients whose intervals contain zero are left unshaded. 

\definecolor{Bneg}{HTML}{F1A99A}
\definecolor{Bpos}{HTML}{9EC5E8}

\begin{table}[t]
\centering
\small
\setlength{\tabcolsep}{5pt}
\renewcommand{\arraystretch}{1.05}
\caption{Posterior mean of each entry of $B$ from BSTREM with $(u_1,u_2)=(2,1)$.}
\label{table:B_heatmap}
\begin{tabular}{@{}lccccc@{}}
\toprule
Variable & Month 0 & Month 12 & Month 24 & Month 36 & Month 48 \\
\midrule
Age & $-0.005$ & $\phantom{-}0.004$ & $\phantom{-}0.009$ & $\phantom{-}0.011$ & $\phantom{-}0.011$ \\
BMI & \cellcolor{Bpos}$\phantom{-}0.031$ & \cellcolor{Bneg}$-0.026$ & \cellcolor{Bneg}$-0.060$ & \cellcolor{Bneg}$-0.078$ & \cellcolor{Bneg}$-0.077$ \\
Diabetes & $\phantom{-}0.004$ & $-0.004$ & $-0.008$ & $-0.011$ & $-0.011$ \\
KL & \cellcolor{Bpos}$\phantom{-}0.031$ & \cellcolor{Bneg}$-0.026$ & \cellcolor{Bneg}$-0.061$ & \cellcolor{Bneg}$-0.079$ & \cellcolor{Bneg}$-0.078$ \\
Medication & \cellcolor{Bpos}$\phantom{-}0.99$ & \cellcolor{Bneg}$-0.82$ & \cellcolor{Bneg}$-1.92$ & \cellcolor{Bneg}$-2.51$ & \cellcolor{Bneg}$-2.46$ \\
Weight & \cellcolor{Bpos}$\phantom{-}0.026$ & \cellcolor{Bneg}$-0.022$ & \cellcolor{Bneg}$-0.050$ & \cellcolor{Bneg}$-0.066$ & \cellcolor{Bneg}$-0.064$ \\
BP\_systolic & $\phantom{-}0.032$ & $-0.026$ & $-0.061$ & $-0.079$ & $-0.078$ \\
BP\_diastolic & $\phantom{-}0.029$ & $-0.024$ & $-0.056$ & $-0.073$ & $-0.072$ \\
Walk20m\_pace & $\phantom{-}0.040$ & \cellcolor{Bneg}$-0.033$ & \cellcolor{Bneg}$-0.076$ & \cellcolor{Bneg}$-0.100$ & \cellcolor{Bneg}$-0.098$ \\
ChairStand\_pace & $-0.007$ & $\phantom{-}0.005$ & $\phantom{-}0.013$ & $\phantom{-}0.017$ & $\phantom{-}0.017$ \\
ChairStand\_time1 & $\phantom{-}0.007$ & $-0.005$ & $-0.013$ & $-0.017$ & $-0.017$ \\
ChairStand\_time2 & $\phantom{-}0.005$ & $-0.004$ & $-0.009$ & $-0.012$ & $-0.011$ \\
Walk20m\_steps1 & $-0.019$ & $\phantom{-}0.016$ & $\phantom{-}0.037$ & $\phantom{-}0.048$ & $\phantom{-}0.047$ \\
Walk20m\_steps2 & $-0.011$ & $\phantom{-}0.009$ & $\phantom{-}0.020$ & $\phantom{-}0.027$ & $\phantom{-}0.026$ \\
Walk20m\_time1 & $-0.039$ & $\phantom{-}0.032$ & \cellcolor{Bpos}$\phantom{-}0.075$ & \cellcolor{Bpos}$\phantom{-}0.097$ & \cellcolor{Bpos}$\phantom{-}0.095$ \\
Walk20m\_time2 & \cellcolor{Bneg}$-0.078$ & \cellcolor{Bpos}$\phantom{-}0.065$ & \cellcolor{Bpos}$\phantom{-}0.15$ & \cellcolor{Bpos}$\phantom{-}0.20$ & \cellcolor{Bpos}$\phantom{-}0.19$ \\
CESD & \cellcolor{Bpos}$\phantom{-}0.14$ & \cellcolor{Bneg}$-0.11$ & \cellcolor{Bneg}$-0.27$ & \cellcolor{Bneg}$-0.35$ & \cellcolor{Bneg}$-0.34$ \\
PCS & \cellcolor{Bneg}$-0.25$ & \cellcolor{Bpos}$\phantom{-}0.21$ & \cellcolor{Bpos}$\phantom{-}0.49$ & \cellcolor{Bpos}$\phantom{-}0.64$ & \cellcolor{Bpos}$\phantom{-}0.63$ \\
MCS & $\phantom{-}0.007$ & $-0.005$ & $-0.012$ & $-0.016$ & $-0.016$ \\
PASE & $\phantom{-}0.028$ & $-0.023$ & $-0.053$ & $-0.069$ & $-0.068$ \\
\bottomrule
\end{tabular}
\end{table}

Each entry of $B$ represents the estimated association between a predictor measured at a particular visit and the month-48 KOOS score, conditional on the remaining predictors, sex, and baseline KOOS. Since the predictors were standardized, the coefficients represent the expected change in month-48 KOOS associated with a one standard deviation increase in the corresponding predictor, holding remaining predictors and covariates constant. For the binary features medication and diabetes, the difference between the groups (coded as 0 and 1) is obtained by dividing the corresponding coefficient estimate by the standard deviation of the original indicator variable. Positive coefficients indicate associations with higher KOOS scores, corresponding to better knee health (less pain and higher functionality), whereas negative coefficients indicate associations with lower KOOS scores.

Several predictors exhibit associations with month-48 KOOS score. BMI, Kellgren--Lawrence (KL) grade, medication use, and depressive symptoms (CESD) have negative posterior mean coefficients at months 12 through 48, all with 95\% HPD intervals excluding zero. For example, the posterior mean coefficient for BMI at month 36 is $-0.078$, indicating that a one standard deviation higher BMI at month 36 is associated with a 0.078 point decrease in month-48 KOOS, holding the remaining predictors and covariates constant. Similarly, the posterior mean coefficient for medication use at month 36 is $-2.51$. Since medication use is a standardized binary variable, we divide this coefficient estimate by the standard deviation of the original binary variable, 0.336: $\frac{-2.51}{0.336}=-7.47$. This means that there is an estimated $-7.47$ difference in month-48 KOOS between participants coded as 1 (did use medication) and those coded as 0 (did not use medication), conditional on the remaining predictors and covariates. In contrast, the physical component summary (PCS) score and 20m walk time have positive coefficients at months 12 through 48, whereas 20m walk pace shows negative coefficients at these same months. Both walking measures indicate that, conditional on the remaining predictors, slower walking at months 12 through 48 is associated with higher month-48 KOOS. Other variables, including age, diabetes, blood pressure, the chair-stand trials, the mental component summary (MCS) score, and the physical activity scale for the elderly (PASE) score, have 95\% HPD intervals containing zero across all visits.

An interesting feature of the estimated coefficient matrix is the similarity in temporal patterns across predictor variables. For example, BMI, KL grade, medication use, and CESD exhibit positive coefficients at baseline, followed by negative coefficients at subsequent visits that increase and decrease in magnitude at the same visits. Conversely, PCS exhibits the opposite pattern. These relationships reflect the reduced-dimensional structure imposed by the selected envelope dimensions. In particular, since $\Gamma_1\in\mathbb{R}^{5\times2}$, $\eta\in\mathbb{R}^{2\times1}$, and $\Gamma_2\in\mathbb{R}^{20\times1}$, the coefficient matrix can be expressed as $B=ab^\top$, where $a=\Gamma_1\eta\in\mathbb{R}^5$ and $b=\Gamma_2\in\mathbb{R}^{20}$. Consequently, each posterior draw of $B$ is at most rank one, with each coefficient given by $B_{tj}=a_tb_j$. Thus, the coefficients for each predictor variable across the five visits are obtained by multiplying the same temporal vector $a$ by a predictor-specific weight $b_j$. This causes the coefficients to follow a common pattern over time, with their magnitudes and directions differing based on $b_j$. Thus, the similarities in temporal patterns seen in Table~\ref{table:B_heatmap} should be interpreted as consequences of the reduced structure rather than evidence of truly identical longitudinal relationships.

Although the common temporal pattern is imposed by the envelope structure, the opposite signs between baseline coefficients and subsequent visit coefficients may also have a meaningful interpretation in the context of longitudinal health measurements. Since the measurements from all five visits are included simultaneously in the model, each coefficient represents an association conditional on the measurements at the remaining visits. So, a positive baseline BMI coefficient followed by negative coefficients at each follow-up visit may indicate associations between the reduction of one's BMI and better month-48 KOOS outcomes. Similarly, the negative baseline coefficient for PCS and positive coefficients for the follow-up visits may reflect a relationship between improvements in physical health over time and better month-48 KOOS outcomes. Thus, the sign flip from baseline coefficients to subsequent visit coefficients does not necessarily indicate contradictory information; rather, it may reflect differences in patients' health trajectories over time. Nonetheless, because the sign reversal is shared across all predictors as a consequence of the envelope structure, these should be considered suggestive interpretations rather than evidence of independently identified longitudinal relationships. 

Table~\ref{table:B_compare_bstrem_cp} in supplementary Section~\ref{sec:add-figs} compares the regression coefficients under BSTREM and CP3 with posterior means and 95\% HPD intervals. Of the 100 coefficients, 42 of the BSTREM 95\% HPD intervals exclude zero, compared to only seven under CP3. Notable differences include the BMI, weight, and CESD variables; all 15 coefficients have intervals excluding zero under BSTREM, whereas none do under CP3. Moreover, the posterior means differ in magnitude, and, in some instances, direction. These discrepancies may reflect the different structural assumptions imposed by the two methods. Despite some of these differences, it is worth noting that no coefficient has 95\% HPD intervals excluding zero in opposite directions --- they are either in the same direction, or one method excludes zero while the other does not. The comparison demonstrates what we already saw in Table \ref{table:real_HPD}: BSTREM produces more concentrated posterior estimates for regression coefficients.

Overall, these results suggest that several longitudinal health measures are associated with month-48 KOOS after adjusting for sex, baseline KOOS, and the remaining predictors. The estimated coefficients also illustrate how the tensor predictor envelope structure imposes relationships among regression coefficients through the reduced-dimensional representation of the predictor.

To compare the predictive performance of the five methods, we conducted five-fold cross-validation. Each method was fitted on four folds, with the 20 predictors in the predictor matrix standardized using only the training data, and evaluated on the held-out fold. Performance was assessed using root mean squared error (RMSE), mean absolute error (MAE), log predictive density (LPD), empirical coverage and mean width of the 95\% posterior predictive intervals, and the average time required to complete one fold, including model fitting and evaluation on the held-out data. We used the same MCMC settings as described above.

\begin{table}[htbp]
\centering
\small
\caption{Comparison of predictive performance based on five-fold cross-validation.}
\label{table:real-data-cv}
\begin{tabular}{lrrrrrr}
\toprule
Method & RMSE & MAE & Log pred.\ density & Coverage & Width & Time (min) \\
\midrule
BLR & 15.86 (0.33) & 12.02 & -4.177 (0.030) & 0.932 & 58.4 & 0.01 \\
CP3 & \textbf{15.19 (0.37)} & \textbf{11.37} & \textbf{-4.137 (0.028)} & 0.937 & 57.8 & 0.61 \\
CP5 & 15.26 (0.37) & 11.45 & -4.141 (0.030) & 0.936 & 57.4 & 1.54 \\
PEM ($u=2$) & 15.74 (0.37) & 11.95 & -4.176 (0.024) & 0.937 & 60.7 & 15.14 \\
BSTREM $(2,1)$ & 16.16 (0.34) & 12.04 & -4.202 (0.021) & 0.929 & 62.6 & 1.03 \\
\bottomrule
\end{tabular}
\end{table}

Table~\ref{table:real-data-cv} summarizes the predictive performance of the five methods. CP3 and CP5 achieve the best predictive performance, with the smallest RMSE and MAE and the largest LPD. BSTREM is slightly behind PEM in predictive performance, while its difference from BLR is within the variability across folds. All five models are well calibrated: between $92.9\%$ and $93.7\%$ of the held out KOOS scores fall within their 95\% posterior predictive intervals, and the interval widths are similar (57.4 to 62.6). The methods differ most in computation time. BSTREM is comparable to the two CP methods, and runs about 15 times faster per fold than PEM. BLR uses direct sampling and is thus the fastest method computationally. Overall, the five methods predict similarly well on these data, with CP regression slightly better.

\section{Conclusion}
\label{section:conclusion}

In this paper, we proposed BSTREM, a Bayesian framework for scalar-on-tensor regression. 
The tensor-valued predictor is assumed to have a separable variance structure, and 
the tensor predictor envelope is used to link the coefficient tensor to the predictor variance structure. 
This approach enables efficient parameter estimation by identifying the component of predictor variation relevant to the regression while excluding those that are immaterial to the response. 

We developed a comprehensive toolkit for practical implementation, including model specification, prior selection, hyperparameter recommendation, posterior sampling algorithm, initial value computation, and structural dimensions determination. 
The accompanying R package provides a ready-to-use implementation of the proposed method. 

Additionally, we studied random positive definite matrices whose $(1, 1)$ entry is constrained to one. 
We derived the corresponding density, discussed suitable parameterization, and obtained the associated Jacobian of transformation. These results are broadly applicable to other statistical models involving such constrained matrices. 

During our real data analysis, we noticed that the residuals were heavier-tailed than a normal distribution, with several participants having unusually large residuals, which suggests that the normality assumption may not hold exactly in practice.
A more robust alternative is to adopt a heavy-tailed distribution, such as the multivariate $t$-distribution. This extension could be developed along the line of RoLEM proposed by \cite{Zeng2026rolem}. We leave this extension to future work and will report the results separately.


\bibsep 5pt
\bibliographystyle{chicago}
\bibliography{references}

\newpage 
\appendix 

\begin{center}
\Large 
Supplementary Material for
``Bayesian Scalar-on-Tensor Regression via Predictor Envelope Models''
\end{center}

\section{Posterior Density}

The parameters to be estimated include 
\begin{align*}
    \theta = \{\mu_X, \gamma, \eta, \sigma^2, P_1, \Omega_1, \Omega_{01}, P_2, \Omega_2, \Omega_{02}\},
\end{align*}
where $\Omega_{2, 11} = 1$.
We need to draw $\theta$ under two different scenarios: from the posterior distribution $\pi(\theta\mid y, X)$ and from the tempered posterior distribution $\pi_{\beta}(\theta\mid y, X)$. The former is used to compute quantities such as posterior means and HPD intervals, whereas the latter is used to compute the WBIC. 
For computing the WBIC, we set $\beta = 1/\log n$. 
When $\beta=1$, the tempered posterior distribution $\pi_{\beta}(\theta\mid y, X)$ reduces to the usual posterior distribution $\pi(\theta\mid y, X)$. 
Therefore, we derive the posterior distribution and sampling algorithm for the general tempered posterior distribution $\pi_{\beta}(\theta\mid y, X)$ below.

The density of the joint tempered posterior distribution of $\theta$ is 
\begin{align*}
  \pi_{\beta}(\theta\mid y, X)
 &\propto 
 [\pi(y\mid X, \theta)\pi(X\mid\theta)]^{\beta} \pi(\mu_X) \pi(\gamma) \pi(\eta\mid\sigma^2)\pi(\sigma^2) \\
 &\qquad \cdot \pi(P_1)\pi(\Omega_1)\pi(\Omega_{01}) \pi(P_2)\pi(\Omega_2) \pi(\Omega_{02}) \\ 
 &\propto 
 (\sigma^2)^{-n\beta/2}
 \exp\left(-\frac{\beta}{2\sigma^2}\sum_{i=1}^n (y_i -\gamma^\top Z_i - \langle B, X_i\rangle)^2  \right) \\
 &\qquad \cdot 
 |\Sigma_1|^{-np_2\beta/2}|\Sigma_2|^{-np_1\beta/2}
 \text{etr}\left(-\frac{\beta}{2}\sum_{i=1}^n\Sigma_1^{-1}(X_i - \mu_X)\Sigma_2^{-1}(X_i - \mu_X)^\top\right) \\
 &\qquad \cdot 
 (\sigma^2)^{-u_1u_2/2}
  \text{etr}\left( -\frac{1}{2\sigma^2} \Lambda_1^{-1}(\eta - \xi)\Lambda_2^{-1}(\eta - \xi)^\top \right)  \\
  &\qquad \cdot  
  (\sigma^2)^{-a-1}e^{-b/\sigma^2} 
   \cdot \prod_{j=1}^2 \text{etr}(M_jP_j) \\
 &\qquad \cdot 
  |\Omega_1|^{-(k_1 + u_1 + 1)/2}
  \text{etr}\left(-\frac{1}{2}\Psi_1\Omega_1^{-1}\right) 
  \cdot 
  |\Omega_2|^{-(k_2 + u_2 +1)/2}  
  \left(\text{tr}(\Psi_2\Omega_2^{-1})\right)^{-u_2k_2/2}  \\
  &\qquad \cdot \prod_{j=1}^2 
  |\Omega_{0j}|^{-(k_{0j} + p_j - u_j + 1)/2}
  \text{etr}\left(-\frac{1}{2}\Psi_{0j}\Omega_{0j}^{-1}\right).  
\end{align*}

We integrate out $\mu_X$, $\gamma$, $\sigma^2$, and $\eta$ from the joint posterior distribution to get the marginal posterior distribution. 

\begin{itemize}
\item 
Integrate out $\mu_X$ and $\gamma$. 
The distribution of $\mu_X$ is $\text{MN}(\bar X, \Sigma_1/(n\beta), \Sigma_2)$ and
the distribution of $\gamma$ is $N(\mu_{\gamma}, \sigma^2\Sigma_{\gamma}/\beta)$, 
where 
$\mu_{\gamma} = (Z^\top Z)^{-1}Z^\top R$, 
$\Sigma_{\gamma} = (Z^\top Z)^{-1}$, and
$R$ is a vector with elements being $r_i = y_i - \langle B, X_i\rangle$. 
After integrating out $\gamma$ and $\mu_X$, the density of the posterior distribution becomes  
\begin{align*}
 &\pi(\eta, \sigma^2, P_1, \Omega_1, \Omega_{01}, P_2, \Omega_2, \Omega_{02}\mid y, X) \\
 &\propto 
 (\sigma^2)^{-(n\beta-q)/2}
 \exp\left(-\frac{\beta}{2\sigma^2} 
 \left(R^\top R - R^\top Z(Z^\top Z)^{-1}Z^\top R \right) \right) \\
 &\qquad\cdot 
 |\Sigma_1|^{-(n\beta-1)p_2/2}|\Sigma_2|^{-(n\beta-1)p_1/2}
 \text{etr}\left(-\frac{\beta}{2}\sum_{i=1}^n\Sigma_1^{-1}\tilde X_i\Sigma_2^{-1}\tilde X_i^\top\right) \\
 &\qquad\cdot 
 (\sigma^2)^{-u_1u_2/2}
  \text{etr}\left( -\frac{1}{2\sigma^2} \Lambda_1^{-1}(\eta - \xi)\Lambda_2^{-1}(\eta - \xi)^\top \right)  \\
  &\qquad\cdot  
  (\sigma^2)^{-a-1}e^{-b/\sigma^2} 
  \cdot \prod_{j=1}^2 \text{etr}(M_jP_j) \\
 &\qquad\cdot 
   |\Omega_1|^{-(k_1 + u_1 + 1)/2}
  \text{etr}\left(-\frac{1}{2}\Psi_1\Omega_1^{-1}\right) 
  \cdot 
  |\Omega_2|^{-(k_2 + u_2 +1)/2}  
  \left(\text{tr}(\Psi_2\Omega_2^{-1})\right)^{-u_2k_2/2} \\
 &\qquad \cdot \prod_{j=1}^2 
  |\Omega_{0j}|^{-(k_{0j} + p_j - u_j + 1)/2}
  \text{etr}\left(-\frac{1}{2}\Psi_{0j}\Omega_{0j}^{-1}\right), 
\end{align*}
where $\tilde X_i = X_i - \bar X$ is the centered tensor and $\bar X = \sum_i X_i/n$. 

\item 
Integrate out $\eta$. 
Notice that $\langle B, \tilde X_i\rangle = \langle \eta, \Gamma_1^\top\tilde X_i\Gamma_2\rangle$. 
The distribution of $\text{vec}(\eta)$ is a multivariate normal distribution $N(\mu_{\eta}, \sigma^2\Sigma_{\eta})$, where
\begin{align*}
  \Sigma_{\eta}
  &= ((\Lambda_2\otimes\Lambda_1)^{-1} + \beta X_{\eta}^\top P_ZX_{\eta})^{-1}, \\
  \mu_{\eta} 
  &= \Sigma_{\eta} ((\Lambda_2\otimes\Lambda_1)^{-1}\text{vec}(\xi) + \beta X_{\eta}^\top P_ZY),
\end{align*}
and $P_Z = I_n - Z(Z^\top Z)^{-1}Z^\top$ and $X_{\eta} \in \mathbb{R}^{n\times u_1u_2}$ with each row of $X_{\eta}$ being $\text{vec}(\Gamma_1^\top \tilde X_i\Gamma_2)^\top$.
After integrating out $\eta$, the density is
\begin{align*}
 &\pi(\sigma^2, P_1, \Omega_1, \Omega_{01}, P_2, \Omega_2, \Omega_{02}\mid y, X) \\
 &\propto 
 (\sigma^2)^{-(n\beta-q)/2}|\Sigma_{\eta}|^{1/2}
 \exp\left(-\frac{1}{2\sigma^2} Q  \right) \\
 &\qquad \cdot 
  |\Sigma_1|^{-(n\beta-1)p_2/2}|\Sigma_2|^{-(n\beta-1)p_1/2}
 \text{etr}\left(-\frac{\beta}{2}\sum_{i=1}^n\Sigma_1^{-1}\tilde X_i\Sigma_2^{-1}\tilde X_i^\top\right) \\
  &\qquad\cdot  
  (\sigma^2)^{-a-1}e^{-b/\sigma^2} 
  \cdot \prod_{j=1}^2 \text{etr}(M_jP_j) \\
 &\qquad \cdot 
   |\Omega_1|^{-(k_1 + u_1 + 1)/2}
  \text{etr}\left(-\frac{1}{2}\Psi_1\Omega_1^{-1}\right) 
  \cdot 
  |\Omega_2|^{-(k_2 + u_2 +1)/2}  
  \left(\text{tr}(\Psi_2\Omega_2^{-1})\right)^{-u_2k_2/2} \\
 &\qquad \cdot \prod_{j=1}^2 
  |\Omega_{0j}|^{-(k_{0j} + p_j - u_j + 1)/2}
  \text{etr}\left(-\frac{1}{2}\Psi_{0j}\Omega_{0j}^{-1}\right), 
\end{align*}
where 
\begin{align*}
    Q = \beta Y^\top P_ZY
  + \text{vec}(\xi)^\top (\Lambda_2\otimes\Lambda_1)^{-1} \text{vec}(\xi) 
  - \mu_{\eta}^\top \Sigma_{\eta}^{-1} \mu_{\eta}.
\end{align*}

\item 
Integrate out $\sigma^2$. 
The distribution of $\sigma^2$ is inverse Gamma($\tilde a$, $\tilde b$), where 
\begin{align*}
 \tilde a
 = a + \frac{n\beta-q}{2}, \quad 
 \tilde b
 = b + \frac{1}{2}Q. 
\end{align*}
After integrating out $\sigma^2$, the density is 
\begin{align*}
 &\pi(P_1, \Omega_1, \Omega_{01}, P_2, \Omega_2, \Omega_{02}\mid y, X) \\
 &\propto 
 \left(b + \frac{1}{2}Q\right)^{-a - (n\beta-q)/2}|\Sigma_{\eta}|^{1/2}\\
 &\qquad\cdot 
  |\Sigma_1|^{-(n\beta-1)p_2/2}|\Sigma_2|^{-(n\beta-1)p_1/2}
 \text{etr}\left(-\frac{\beta}{2}\sum_{i=1}^n\Sigma_1^{-1}\tilde X_i\Sigma_2^{-1}\tilde X_i^\top\right) \\
  &\qquad 
  \cdot \prod_{j=1}^2 \text{etr}(M_jP_j)  \\
 &\qquad\cdot 
   |\Omega_1|^{-(k_1 + u_1 + 1)/2}
  \text{etr}\left(-\frac{1}{2}\Psi_1\Omega_1^{-1}\right) 
  \cdot 
  |\Omega_2|^{-(k_2 + u_2 +1)/2}  
  \left(\text{tr}(\Psi_2\Omega_2^{-1})\right)^{-u_2k_2/2} \\  
  &\qquad\cdot \prod_{j=1}^2 
  |\Omega_{0j}|^{-(k_{0j} + p_j - u_j + 1)/2}
  \text{etr}\left(-\frac{1}{2}\Psi_{0j}\Omega_{0j}^{-1}\right). 
\end{align*}
\end{itemize}

Note that $Q\in\mathbb{R}$ and $\Sigma_{\eta}\in\mathbb{R}^{u_1u_2\times u_1u_2}$ depend on $\Gamma_1$ and $\Gamma_2$, but not on $\Omega_j$ or $\Omega_{0j}$. 
Let $Y_c = P_ZY$ denote the residual of regressing $Y$ against $Z$ and $X_c$ the residual of regressing $X$ against $Z$. 
Denote 
\begin{align*}
    S_{YY} = Y_c^\top Y_c = \sum_{i=1}^n y_{c, i}^2 \in \mathbb{R}, \qquad 
    S_{YX} = \sum_{i=1}^n y_{c, i}X_{c, i} \in \mathbb{R}^{p_1\times p_2}, \\ 
    S_{XX} = \sum_{i=1}^n \text{vec}(X_{c, i})\text{vec}(X_{c, i})^\top \in \mathbb{R}^{p_1p_2\times p_1p_2}.
\end{align*}
We introduce more notation 
\begin{align*}
    A_{\Gamma} 
    &= (\Lambda_2\otimes\Lambda_1)^{-1} + \beta (\Gamma_2\otimes\Gamma_1)^\top S_{XX} (\Gamma_2\otimes \Gamma_1), \\
    \tilde\xi 
    &= \Lambda_1^{-1} \xi \Lambda_2^{-1} + \beta \Gamma_1^\top S_{YX}\Gamma_2, \\
    Q_{\Gamma} 
    &= \beta S_{YY} + \text{tr}(\Lambda_1^{-1}\xi\Lambda_2^{-1}\xi^\top) 
    - \text{vec}(\tilde\xi)^\top A_{\Gamma}^{-1} \text{vec}(\tilde\xi). 
\end{align*}
The density of the marginal posterior distribution of $\theta^* = \{P_1, P_2, \Omega_1, \Omega_{01}, \Omega_2, \Omega_{02}\}$ is  
\begin{align*}
 \pi(\theta^*\mid Y, X)
 &\propto 
 \left(2b + Q_{\Gamma}\right)^{-(2a + n\beta -q)/2}|A_{\Gamma}|^{-1/2} 
  \cdot \prod_{j=1}^2 \text{etr}(M_jP_j)  \\
 &\qquad\cdot 
  |\Sigma_1|^{-(n\beta-1)p_2/2}|\Sigma_2|^{-(n\beta-1)p_1/2}
 \text{etr}\left(-\frac{\beta}{2}\sum_{i=1}^n\Sigma_1^{-1}\tilde X_i\Sigma_2^{-1}\tilde X_i^\top\right) \\
 &\qquad\cdot 
   |\Omega_1|^{-(k_1 + u_1 + 1)/2}
  \text{etr}\left(-\frac{1}{2}\Psi_1\Omega_1^{-1}\right) 
  \cdot 
  |\Omega_2|^{-(k_2 + u_2 +1)/2}  
  \left(\text{tr}(\Psi_2\Omega_2^{-1})\right)^{-u_2k_2/2} \\
 &\qquad \cdot \prod_{j=1}^2 
  |\Omega_{0j}|^{-(k_{0j} + p_j - u_j + 1)/2}
  \text{etr}\left(-\frac{1}{2}\Psi_{0j}\Omega_{0j}^{-1}\right).
\end{align*}
Notice that both $A_{\Gamma}$ and $Q_{\Gamma}$ depend on $\Gamma_1$ and $\Gamma_2$, or equivalently, $P_1$ and $P_2$. 
We cannot integrate out more parameters. We can sample these parameters using a Metropolis-within-Gibbs algorithm. 
\begin{itemize}
\item 
The conditional distributions of $\Omega_1$, $\Omega_{01}$, $\Omega_{02}$ are all inverse Wishart distributions. 
\begin{align*}
  \Omega_1 &\sim W^{-1}
  \left(k_1 + (n\beta-1)p_2, \Psi_1 + \beta \Gamma_1^\top\sum_{i=1}^n\tilde X_i\Sigma_2^{-1}\tilde X_i^\top\Gamma_1\right), \\
  \Omega_{01} &\sim W^{-1}
  \left(k_{01} + (n\beta-1)p_2, \Psi_{01} + \beta \Gamma_{01}^\top\sum_{i=1}^n\tilde X_i\Sigma_2^{-1}\tilde X_i^\top\Gamma_{01}\right), \\
  \Omega_{02} &\sim W^{-1}
  \left(k_{02} + (n\beta-1)p_1, \Psi_{02} + \beta \Gamma_{02}^\top\sum_{i=1}^n\tilde X_i^\top\Sigma_1^{-1}\tilde X_i\Gamma_{02}\right). 
\end{align*}

\item 
The distribution of $\Omega_2$ is not standard. The log density is 
\begin{align*}
-\frac{k_2 + (n\beta-1)p_1 + u_2 + 1}{2} \log|\Omega_2|
 -\frac{\beta}{2}\text{tr}\left(\sum_{i=1}^n\Sigma_1^{-1}\tilde X_i\Sigma_2^{-1}\tilde X_i^\top\right) 
  -\frac{u_2k_2}{2}\log\left(\text{tr}(\Psi_2\Omega_2^{-1})\right). 
\end{align*}

\item 
The distribution of $P_1$ or $P_2$ is not standard. The log-density is 
\begin{align*}
  -\frac{2a + n\beta-q}{2} \log(2b + Q_{\Gamma})
  -\frac{1}{2}\log|A_{\Gamma}| 
  -\frac{\beta}{2}\text{tr}\left(\sum_{i=1}^n\Sigma_1^{-1}\tilde X_i\Sigma_2^{-1}\tilde X_i^\top\right) 
  + \text{tr}(M_jP_j). 
\end{align*}
\end{itemize}

\section{Proof of Proposition~\ref{prop:distr}}

\begin{proof}[Proof of Proposition~\ref{prop:distr}]
Let the distribution of $\Omega$ be inverse-Wishart $W^{-1}(k, \Psi)$ with density 
\begin{align*}
	f(\Omega) 
	= c^{-1} |\Psi|^{k /2} |\Omega|^{-(k + u +1)/2} 
	\text{etr}\left(-\frac{1}{2} \Psi \Omega^{-1}\right),
\end{align*} 
where $c = 2^{uk/2} \Gamma_{u}(k /2)$ is a normalization constant 
and $\Gamma_{u}(\cdot)$ is the multivariate Gamma function. 
Consider the transformation, $\Omega \mapsto (\Omega_{11}, \tilde\Omega)$, where $\tilde\Omega = \Omega/\Omega_{11}$. This transformation is one-to-one with Jacobian
\begin{align*}
	J(\Omega \mapsto (\Omega_{11}, \tilde\Omega))
	= \Omega_{11}^{u(u+1)/2 - 1}.
\end{align*}
The density of $(\Omega_{11}, \tilde\Omega)$ is 
\begin{align*}
	f(\Omega_{11}, \tilde \Omega) 
   &= c^{-1} |\Psi|^{k /2} |\Omega_{11}\tilde\Omega|^{-(k + u+1)/2} 
	\text{etr}\left(-\frac{1}{2} \Psi \Omega_{11}^{-1}\tilde\Omega^{-1}\right)
	\cdot \Omega_{11}^{u(u+1)/2 - 1} \\
   &= c^{-1} |\Psi|^{k /2} |\tilde\Omega|^{-(k + u+1)/2} 
	\exp\left(-\frac{1}{2} \Omega_{11}^{-1} \text{tr}\left(\Psi \tilde\Omega^{-1}\right)\right)
	\cdot \Omega_{11}^{-uk/2 - 1}.
\end{align*} 
It is the density of an inverse gamma distribution for $\Omega_{11}$. 
Integrate out $\Omega_{11}$ and we have the marginal density of $\tilde\Omega$,
\begin{align*}
	f(\tilde\Omega)
   &= \int_{0}^{\infty} f(\Omega_{11}, \tilde\Omega) d\Omega_{11} \\
   &= c^{-1} |\Psi|^{k /2} |\tilde\Omega|^{-(k + u +1)/2} \cdot 
	\Gamma(uk/2)\left(\frac{1}{2}\text{tr}(\Psi\tilde\Omega^{-1})\right)^{-uk/2} \\
   &= \frac{1}{2^{uk/2} \Gamma_{u}(k /2)} 
    \Gamma(uk/2)\cdot |\Psi|^{k /2} |\tilde\Omega|^{-(k + u+1)/2}  
	\left(\frac{1}{2}\text{tr}(\Psi\tilde\Omega^{-1})\right)^{-uk/2} \\
   &= \frac{\Gamma(uk/2)}{\Gamma_{u}(k /2)} 
    \cdot |\Psi|^{k /2} \cdot |\tilde\Omega|^{-(k + u+1)/2}  
	\left(\text{tr}(\Psi\tilde\Omega^{-1})\right)^{-uk/2}
\end{align*} 
This density is invariant to the scaling of $\Psi$, that is, $\Psi$ and $a\Psi$ yield the same density function. 
\end{proof}

\section{Competing Models in Simulation Studies}
\label{sec:competing-models}

In the simulation studies, we compared the performance of BSTREM with several competing models, including 
Bayesian linear regression, Bayesian predictor envelope model, and Bayesian tensor regression via CP decomposition. In this section, we briefly describe how these competing models are implemented. 

\subsection{Bayesian linear regression}
\label{sec:competitor-no-envelope}

When the envelope structure is removed, BSTREM essentially reduces to a Bayesian linear regression model.
Specifically, we set $u_1 = p_1$ and $u_2 = p_2$, so that $\Gamma_1 = I_{p_1}$, $\Gamma_2 = I_{p_2}$ can be taken without loss of generality. In this case, $\Gamma_{01}$ and $\Gamma_{02}$ are vacuous ($p_j\times 0$), $\Omega_{01}$ and $\Omega_{02}$ are also vacuous, and the projection matrices $P_1 = I_{p_1}$, $P_2 = I_{p_2}$ are fixed rather than estimated.
Replacing $\eta$ with $B$ and using $\langle B,X_i\rangle = \text{vec}(B)^\top\text{vec}(X_i)$ reduces the model to an ordinary linear regression of $y_i$ on $(Z_i,\text{vec}(X_i))$. There is no envelope subspace to
estimate. Moreover, because the regression coefficient $B$ enters the model only through
$\langle B,X_i\rangle$ and is not linked to the covariance of $X$, the distribution of $X$ need not be
modeled here and $\Sigma_1$, $\Sigma_2$ are not estimated either. 

We write the linear regression model as 
\begin{align*}
  y_i = \gamma^\top Z_i + \langle B, X_i\rangle + \varepsilon_i, \qquad \varepsilon_i\sim N(0,\sigma^2),
  \qquad i=1,\ldots,n,
\end{align*}
where $\gamma\in\mathbb{R}^q$ and $B\in\mathbb{R}^{p_1\times p_2}$ is an \emph{unconstrained} coefficient matrix. The parameter set to be estimated is $\theta = \{\gamma, B, \sigma^2\}$. 
Consider the following prior distributions, 
\begin{align*}
  \pi(\gamma)&\propto 1, \quad 
  B\mid\sigma^2 \sim \text{MN}(\Xi,\sigma^2\Lambda_1,\Lambda_2), \quad 
  \sigma^2\sim\text{IG}(a,b).
\end{align*}
Here, the hyperparameters $\Xi\in\mathbb{R}^{p_1\times p_2}$, $\Lambda_1\in\mathbb{R}^{p_1\times p_1}$,
$\Lambda_2\in\mathbb{R}^{p_2\times p_2}$, and $a$, $b>0$ play the same role as $\xi$, $\Lambda_1$, $\Lambda_2$, $a$, $b$ in BSTREM.
The default hyperparameter values are $\Xi = 0$, $\Lambda_1 = 1000\,I_{p_1}$, $\Lambda_2 = I_{p_2}$, and 
$a = b = 0.001$.

The above prior distributions are conjugate, and the posterior distribution of $\theta = \{\gamma,B,\sigma^2\}$ is available in closed form, exactly as in ordinary Bayesian linear regression. 
Therefore, posterior samples can be generated directly from the corresponding standard distributions, without the need for Markov chain Monte Carlo. 

The sufficient statistics $S_{YY}$, $S_{YX}$, and $S_{XX}$ are exactly those defined in the main article. 
Since $\Gamma_1 = I_{p_1}$ and $\Gamma_2=I_{p_2}$ are fixed, the corresponding analogues of $A_\Gamma$, $\tilde\xi$, and $Q_\Gamma$ are \emph{constants} that can be computed once from the data:
\begin{align*}
  A_B &= (\Lambda_2\otimes\Lambda_1)^{-1} + \beta S_{XX} \ \in\mathbb{R}^{p_1p_2\times p_1p_2}, \\
  \tilde\Xi &= \Lambda_1^{-1}\Xi\Lambda_2^{-1} + \beta S_{YX} \ \in\mathbb{R}^{p_1\times p_2}, \\
  Q_B &= \beta S_{YY} + \text{tr}(\Lambda_1^{-1}\Xi\Lambda_2^{-1}\Xi^\top)
    - \text{vec}(\tilde\Xi)^\top A_B^{-1}\text{vec}(\tilde\Xi) \ \in\mathbb{R}.
\end{align*}
We can generate posterior samples using the following steps: 
\begin{enumerate} 
\item 
Draw $\sigma^2$ from $\text{IG}(a+(n\beta-q)/2,\ b+Q_B/2)$.
\item 
Given the newly drawn $\sigma^2$, 
draw $\text{vec}(B)\mid\sigma^2\sim N(A_B^{-1}\text{vec}(\tilde\Xi),\sigma^2A_B^{-1})$.
\item 
Given the newly drawn $B$ and $\sigma^2$,
draw $\gamma\mid B,\sigma^2\sim N(\mu_\gamma,\sigma^2\Sigma_\gamma/\beta)$.
\end{enumerate}
Because $\sigma^2$ is drawn from its marginal posterior distribution, which does not depend on $\gamma$ and $B$, Steps 1--3 can be repeated independently $S$ times to obtain $S$ independent draws from the posterior distribution.

\subsection{Bayesian predictor envelope model}
\label{sec:competitor-vector-envelope}

If we ignore the tensor structure of $X_i$ and fit an envelope model using the vectorized $X_i$, then BSTREM reduces to the envelope model for vector-valued predictors. Specifically, let $X_i \in \mathbb{R}^p$. We write the model as
\begin{align*}
  y_i = \gamma^\top Z_i + \eta^\top\Gamma^\top X_i + \varepsilon_i, 
  \qquad 
  \varepsilon_i\sim N(0,\sigma^2), 
  \qquad i = 1, \ldots, n, \\
  X_i \sim N_p(\mu_X,\Sigma),  \qquad 
  \Sigma = \Gamma\Omega\Gamma^\top + \Gamma_0\Omega_0\Gamma_0^\top, 
\end{align*}
where $\gamma\in\mathbb{R}^q$, $\eta\in\mathbb{R}^u$, $\mu_X\in\mathbb{R}^p$,   
$\Gamma\in\mathbb{R}^{p\times u}$, and $\Gamma_0\in\mathbb{R}^{p\times(p-u)}$
satisfy 
\begin{align*}
   \Gamma^\top\Gamma = I_u, \quad 
   \Gamma_0^\top\Gamma_0 = I_{p-u}, \quad
   \Gamma^\top\Gamma_0 = 0. 
\end{align*}
Here, $\Sigma\in\mathbb{R}^{p\times p}$, $\Omega\in\mathbb{R}^{u\times u}$, and $\Omega_0\in\mathbb{R}^{(p-u)\times(p-u)}$ are positive definite. 
Similar to BSTREM, $\Gamma$ and $\Gamma_0$ are not individually identifiable, whereas $P=\Gamma\Gamma^\top$ is identifiable. Therefore, the parameter to be estimated is 
\begin{align*}
  \theta = \{\mu_X,\gamma,\eta,\sigma^2,P,\Omega,\Omega_0\}. 
\end{align*}
Consider the following prior distributions. 
\begin{align*}
  \pi(\mu_X) \propto 1, \qquad \pi(\gamma)\propto 1, \qquad 
  \eta\mid\sigma^2 \sim N(\xi,\sigma^2\Lambda), \qquad 
  \sigma^2\sim\text{IG}(a,b), \\
  \Omega \sim W^{-1}(k,\Psi), \qquad 
  \Omega_0 \sim W^{-1}(k_0,\Psi_0), \qquad 
  \pi(P) \propto \text{etr}(MP).
\end{align*}
The hyperparameters are $\xi\in\mathbb{R}^u$; 
positive matrices $\Lambda\in\mathbb{R}^{u\times u}$, $\Psi\in\mathbb{R}^{u\times u}$,  $\Psi_0\in\mathbb{R}^{(p-u)\times(p-u)}$; 
positive constants $k$, $k_0$, $a$, $b$; and
a symmetric matrix $M\in\mathbb{R}^{p\times p}$. 
The default hyperparameter values are 
$\xi = 0$, $\Lambda=1000\,I_u$, $k=u+1$, $\Psi=0.001\,I_u$, $k_0=(p-u)+1$, $\Psi_0=0.001\,I_{p-u}$,
$a=b=0.001$, and $M=0.001\,I_p$.

The sufficient statistics can be defined similarly. 
Let $\bar X=n^{-1}\sum_iX_i$ and $\tilde X_i=X_i - \bar X$.
Let $y_{c,i}$ denote the residual of regressing $y_i$ on $Z_i$, 
and $X_{c,i}$ the residual of regressing $\tilde X_i$ on $Z_i$. 
Let $P_Z=I_n-Z(Z^\top Z)^{-1}Z^\top$. 
We define the sufficient statistics as 
\begin{align*}
  S_{YY}=\sum_{i=1}^ny_{c,i}^2\in\mathbb{R}, \qquad 
  S_{YX}=\sum_{i=1}^ny_{c,i}X_{c,i}\in\mathbb{R}^p, \\
  S_{XX}=\sum_{i=1}^nX_{c,i}X_{c,i}^\top\in\mathbb{R}^{p\times p} \qquad
  S_X=\sum_{i=1}^n\tilde X_i\tilde X_i^\top\in\mathbb{R}^{p\times p}.
\end{align*}
Define the following quantities depending on $\Gamma$, or equivalently $P$.
\begin{align*}
  A_\Gamma &= \Lambda^{-1} + \beta\,\Gamma^\top S_{XX}\Gamma \ \in\mathbb{R}^{u\times u}, \\
  \tilde\xi &= \Lambda^{-1}\xi + \beta\,\Gamma^\top S_{YX} \ \in\mathbb{R}^u, \\
  Q_\Gamma &= \beta S_{YY} + \xi^\top\Lambda^{-1}\xi - \tilde\xi^\top A_\Gamma^{-1}\tilde\xi \ \in\mathbb{R}.
\end{align*}

Similar to the sampling algorithm for BSTREM, we integrate out $\mu_X$, $\gamma$, $\eta$, $\sigma^2$, $\Omega$, and $\Omega_0$ to obtain the marginal posterior distribution of $P$. The density of $P$ is 
\begin{align*}
 \pi_\beta(P\mid Y,X)
 &\propto (2b+Q_\Gamma)^{-(2a+n\beta-q)/2}\,|A_\Gamma|^{-1/2}\cdot\text{etr}(MP) \\
 &\qquad\cdot \big|\Psi+\beta\,\Gamma^\top S_X\Gamma\big|^{-(k+n\beta-1)/2}
   \cdot \big|\Psi_0+\beta\,\Gamma_0^\top S_X\Gamma_0\big|^{-(k_0+n\beta-1)/2}. 
\end{align*}
We reparameterize $P$ in terms of $A$ and update $A$ using the standard Metropolis-Hastings algorithm with a random walk proposal, where the increment is generated from $N(0, \delta_P)$. The Jacobian of the transformation from $P$ to $A$ must be included when evaluating the posterior density in terms of $A$. 

The remaining parameters can be sampled either immediately after each $A$ is drawn or in a batch after all draws of $A$ have been obtained. For each draw of $A$, we first compute the corresponding $P$, $\Gamma$, and $\Gamma_0$, and then follow the steps below to sample the remaining parameters.
\begin{enumerate}
\item 
Draw $\Omega\sim W^{-1}\!\big(k+(n\beta-1),\Psi+\beta\Gamma^\top S_X\Gamma\big)$.
\item 
Draw $\Omega_0\sim W^{-1}\!\big(k_0+(n\beta-1),\Psi_0+\beta\Gamma_0^\top S_X\Gamma_0\big)$.
\item 
Compute $\Sigma=\Gamma\Omega\Gamma^\top+\Gamma_0\Omega_0\Gamma_0^\top$.
\item 
Draw $\sigma^2\sim\text{IG}(a+(n\beta-q)/2,b+Q_\Gamma/2)$.
\item 
Draw $\eta\sim N(\mu_\eta,\sigma^2\Sigma_\eta)$, where 
$\Sigma_\eta=\big(\Lambda^{-1}+\beta X_\eta^\top P_ZX_\eta\big)^{-1}$ 
$\mu_\eta=\Sigma_\eta\big(\Lambda^{-1}\xi+\beta X_\eta^\top P_ZY\big)$, and
$X_\eta\in\mathbb{R}^{n\times u}$ with the $i$th row being $(\Gamma^\top\tilde X_i)^\top$. 

\item 
Draw $\gamma\sim N(\mu_\gamma,\sigma^2\Sigma_\gamma/\beta)$, where
$\mu_\gamma=(Z^\top Z)^{-1}Z^\top R$, $\Sigma_\gamma=(Z^\top Z)^{-1}$ and 
$R\in\mathbb{R}^n$ is the vector with entries $r_i=y_i-\gamma^\top Z_i-\eta^\top\Gamma^\top X_i$.
\item 
Draw $\mu_X\sim N(\bar X,\Sigma/(n\beta))$.
\end{enumerate}

\subsection{Bayesian tensor regression via rank-$R$ CP-decomposition}
\label{sec:competitor-cp}

This approach uses a different dimension-reduction strategy from the envelope model. Specifically, we impose a low-rank structure on the coefficient matrix $B$ through a rank-$R$ CP decomposition. Because $B$ is not linked to the covariance structure of $X$, we do not model the distribution of $X$, and therefore $\Sigma_1$ and $\Sigma_2$ are not estimated.

We write the model as 
\begin{align*}
  y_i = \gamma^\top Z_i + \langle B,X_i\rangle + \varepsilon_i, \qquad \varepsilon_i\sim N(0,\sigma^2),
  \qquad i=1,\ldots,n,
\end{align*}
where $\gamma\in\mathbb{R}^q$ and $B\in\mathbb{R}^{p_1\times p_2}$ admits a rank-$R$ CP decomposition of the form 
\begin{align*}
  B = AC^\top = \sum_{r=1}^R a_r c_r^\top, \qquad 
  A=[a_1,\ldots,a_R]\in\mathbb{R}^{p_1\times R}, \quad
  C=[c_1,\ldots,c_R]\in\mathbb{R}^{p_2\times R},
\end{align*}
Unlike $\Gamma_1$ and $\Gamma_2$ in BSTREM, $A$ and $C$ are not subject to orthonormality constraints. 
The parameter set to be estimated is 
\begin{align*}
  \theta = \{\gamma,A,C,\sigma^2\}.
\end{align*}
Consider the following prior distributions. 
\begin{align*}
  \pi(\gamma)&\propto1, \qquad 
  A\mid\sigma^2 \sim \text{MN}(0,\sigma^2I_{p_1},\Lambda_A), \qquad 
  C\mid\sigma^2 \sim \text{MN}(0,\sigma^2I_{p_2},\Lambda_C), \qquad 
  \sigma^2\sim\text{IG}(a,b).
\end{align*}
The hyperparameters are positive definite matrices $\Lambda_A\in\mathbb{R}^{R\times R}$ and $\Lambda_C\in\mathbb{R}^{R\times R}$ and positive constants $a$ and $b$. 
The default hyperparameter values are $\Lambda_A=1000\,I_R$, $\Lambda_C=1000\,I_R$,
and $a=b=0.001$.

Let $\tilde X_i=X_i-\bar X$ and $P_Z=I_n-Z(Z^\top Z)^{-1}Z^\top$. Define 
$X_A \in \mathbb{R}^{n\times p_1R}$ with the $i$th row being $\text{vec}(\tilde X_iC)^\top$ and 
$X_C \in \mathbb{R}^{n\times p_2R}$ with the $i$th row being $\text{vec}(\tilde X_i^\top A)^\top$.
Because the regression model is linear in $A$ conditional on $C$ and linear in $C$ conditional on $A$, 
we can derive a Gibbs sampler to draw samples from the posterior distribution. 
One sweep of the Gibbs sampler is as follows.
\begin{enumerate} 
\item 
Draw $A$ from $\text{vec}(A)\sim N(\mu_A,\sigma^2\Sigma_A)$, where 
\begin{align*}
\Sigma_A = ((\Lambda_A\otimes I_{p_1})^{-1} + \beta X_A^\top P_ZX_A)^{-1}, \qquad 
\mu_A = \Sigma_A\,\beta X_A^\top P_ZY. 
\end{align*}

\item 
Draw $C$ from $\text{vec}(C)\sim N(\mu_C,\sigma^2\Sigma_C)$, where 
\begin{align*}
\Sigma_C = \big((\Lambda_C\otimes I_{p_2})^{-1} + \beta X_C^\top P_ZX_C\big)^{-1}, \qquad 
\mu_C = \Sigma_C\,\beta X_C^\top P_ZY. 
\end{align*}
\item 
Draw $\sigma^2$ from the IG($\tilde a$, $\tilde b$), where 
\begin{align*}
\tilde a
&= a + \frac{n\beta - q + p_1R + p_2R}{2}, \\
\tilde b 
&= b + \frac12\Big[\beta\big(Y-X_A\text{vec}(A)\big)^\top P_Z\big(Y-X_A\text{vec}(A)\big) 
     + \text{tr}(A^\top A\Lambda_A^{-1}) + \text{tr}(C^\top C\Lambda_C^{-1})\Big]. 
\end{align*}
\item 
Draw $\gamma$ from $N(\mu_\gamma,\sigma^2\Sigma_\gamma/\beta)$, where 
$\mu_\gamma=(Z^\top Z)^{-1}Z^\top R$, $\Sigma_\gamma=(Z^\top Z)^{-1}$, and $R\in\mathbb{R}^n$ is the vector with entries $r_i = y_i - \langle AC^\top, X_i\rangle$.
\end{enumerate}

\section{Additional Tables and Figures}
\label{sec:add-figs}

\begin{table}[htbp]
\centering
\footnotesize
\setlength{\tabcolsep}{2pt}
\renewcommand{\arraystretch}{1.4}

\caption{95\% HPD interval of each entry of $B$ from BSTREM with $(u_1,u_2)=(2,1)$. Intervals that do not include 0 are in bold.}
\label{table:oai_B_supplement}

\resizebox{\textwidth}{!}{%
\begin{tabular}{@{}lccccc@{}}
\toprule
Variable & Month 0 & Month 12 & Month 24 & Month 36 & Month 48 \\
\midrule
Age & ($-$0.016, 0.005) & ($-$0.003, 0.012) & ($-$0.008, 0.026) & ($-$0.011, 0.034) & ($-$0.010, 0.033) \\
BMI & \textbf{(0.002, 0.062)} & \textbf{($-$0.042, $-$0.011)} & \textbf{($-$0.091, $-$0.030)} & \textbf{($-$0.119, $-$0.039)} & \textbf{($-$0.117, $-$0.038)} \\
Diabetes & ($-$0.017, 0.031) & ($-$0.021, 0.015) & ($-$0.051, 0.031) & ($-$0.065, 0.042) & ($-$0.064, 0.040) \\
KL & \textbf{(0.004, 0.062)} & \textbf{($-$0.040, $-$0.013)} & \textbf{($-$0.085, $-$0.036)} & \textbf{($-$0.112, $-$0.047)} & \textbf{($-$0.110, $-$0.045)} \\
Medication & \textbf{(0.169, 1.812)} & \textbf{($-$1.143, $-$0.503)} & \textbf{($-$2.254, $-$1.602)} & \textbf{($-$2.991, $-$2.053)} & \textbf{($-$2.933, $-$2.007)} \\
\midrule
Weight & \textbf{(0.001, 0.052)} & \textbf{($-$0.036, $-$0.008)} & \textbf{($-$0.079, $-$0.024)} & \textbf{($-$0.101, $-$0.029)} & \textbf{($-$0.099, $-$0.028)} \\
BP\_systolic & ($-$0.071, 0.142) & ($-$0.105, 0.051) & ($-$0.233, 0.117) & ($-$0.307, 0.152) & ($-$0.285, 0.165) \\
BP\_diastolic & ($-$0.080, 0.152) & ($-$0.110, 0.061) & ($-$0.243, 0.141) & ($-$0.314, 0.184) & ($-$0.301, 0.189) \\
Walk20m\_pace & ($-$0.003, 0.094) & \textbf{($-$0.066, $-$0.004)} & \textbf{($-$0.142, $-$0.008)} & \textbf{($-$0.187, $-$0.011)} & \textbf{($-$0.183, $-$0.011)} \\
ChairStand\_pace & ($-$0.066, 0.052) & ($-$0.037, 0.047) & ($-$0.079, 0.112) & ($-$0.108, 0.142) & ($-$0.101, 0.144) \\
ChairStand\_time1 & ($-$0.047, 0.071) & ($-$0.049, 0.036) & ($-$0.115, 0.078) & ($-$0.144, 0.108) & ($-$0.141, 0.105) \\
ChairStand\_time2 & ($-$0.051, 0.068) & ($-$0.048, 0.039) & ($-$0.110, 0.086) & ($-$0.140, 0.117) & ($-$0.136, 0.114) \\
Walk20m\_steps1 & ($-$0.060, 0.012) & ($-$0.010, 0.040) & ($-$0.020, 0.093) & ($-$0.025, 0.124) & ($-$0.024, 0.121) \\
Walk20m\_steps2 & ($-$0.048, 0.021) & ($-$0.015, 0.035) & ($-$0.037, 0.077) & ($-$0.048, 0.100) & ($-$0.045, 0.099) \\
Walk20m\_time1 & ($-$0.095, 0.005) & ($-$0.000, 0.066) & \textbf{(0.001, 0.146)} & \textbf{(0.001, 0.193)} & \textbf{(0.002, 0.188)} \\
Walk20m\_time2 & \textbf{($-$0.164, $-$0.006)} & \textbf{(0.024, 0.109)} & \textbf{(0.070, 0.240)} & \textbf{(0.084, 0.309)} & \textbf{(0.081, 0.302)} \\
\midrule
CESD & \textbf{(0.011, 0.276)} & \textbf{($-$0.188, $-$0.046)} & \textbf{($-$0.399, $-$0.135)} & \textbf{($-$0.533, $-$0.182)} & \textbf{($-$0.520, $-$0.178)} \\
PCS & \textbf{($-$0.490, $-$0.031)} & \textbf{(0.106, 0.319)} & \textbf{(0.300, 0.672)} & \textbf{(0.393, 0.893)} & \textbf{(0.381, 0.874)} \\
MCS & ($-$0.100, 0.108) & ($-$0.078, 0.072) & ($-$0.186, 0.162) & ($-$0.239, 0.216) & ($-$0.231, 0.217) \\
PASE & ($-$0.055, 0.121) & ($-$0.084, 0.045) & ($-$0.193, 0.098) & ($-$0.261, 0.119) & ($-$0.253, 0.120) \\

\bottomrule
\end{tabular}%
}
\end{table}

{\scriptsize
\setlength{\tabcolsep}{1pt}
\renewcommand{\arraystretch}{1.2}
\setlength{\LTcapwidth}{\linewidth}

\begin{longtable}{@{}llcc@{\hspace{12pt}}llcc@{}}
\caption{Posterior means and 95\% HPD intervals (in parentheses) of each entry of $B$ under BSTREM with $(u_1,u_2)=(2,1)$ and CP3. Bold entries indicate intervals that exclude zero.}
\label{table:B_compare_bstrem_cp}\\
\toprule
Variable & Mo. & BSTREM & CP3 &
Variable & Mo. & BSTREM & CP3 \\
\midrule
\endfirsthead

\multicolumn{8}{l}{\scriptsize\textit{Table \thetable\ continued}}\\
\toprule
Variable & Mo. & BSTREM & CP3 &
Variable & Mo. & BSTREM & CP3 \\
\midrule
\endhead

\midrule
\multicolumn{8}{r}{\scriptsize\textit{Continued on next page}}\\
\endfoot

\bottomrule
\endlastfoot

Age & 0
& \est{$-0.005$}{($-0.016$, $0.005$)}
& \est{$-0.578$}{($-2.560$, $1.547$)}
& Chair time (1) & 0
& \est{$0.007$}{($-0.047$, $0.071$)}
& \est{$-0.105$}{($-1.267$, $1.097$)} \\
\addlinespace[2pt]

& 12
& \est{$0.004$}{($-0.003$, $0.012$)}
& \est{$-0.138$}{($-2.676$, $2.328$)}
& & 12
& \est{$-0.005$}{($-0.049$, $0.036$)}
& \est{$-0.205$}{($-1.679$, $1.084$)} \\
\addlinespace[2pt]
& 24
& \est{$0.009$}{($-0.008$, $0.026$)}
& \est{$0.302$}{($-1.586$, $2.132$)}
& & 24
& \est{$-0.013$}{($-0.115$, $0.078$)}
& \est{$0.150$}{($-0.969$, $1.366$)} \\
\addlinespace[2pt]
& 36
& \est{$0.011$}{($-0.011$, $0.034$)}
& \est{$0.567$}{($-1.411$, $2.606$)}
& & 36
& \est{$-0.017$}{($-0.144$, $0.108$)}
& \est{$0.094$}{($-1.339$, $1.415$)} \\
\addlinespace[2pt]
& 48
& \est{$0.011$}{($-0.010$, $0.033$)}
& \est{$1.644$}{($-0.055$, $3.401$)}
& & 48
& \est{$-0.017$}{($-0.141$, $0.105$)}
& \est{$0.447$}{($-1.625$, $2.520$)} \\

\addlinespace[6pt]

BMI & 0
& \sigest{$0.031$}{($0.002$, $0.062$)}
& \est{$0.270$}{($-1.412$, $2.122$)}
& Chair time (2) & 0
& \est{$0.005$}{($-0.051$, $0.068$)}
& \est{$-0.012$}{($-1.587$, $1.536$)} \\
\addlinespace[2pt]

& 12
& \sigest{$-0.026$}{($-0.042$, $-0.011$)}
& \est{$0.065$}{($-1.917$, $2.179$)}
& & 12
& \est{$-0.004$}{($-0.048$, $0.039$)}
& \est{$0.950$}{($-0.718$, $2.895$)} \\
\addlinespace[2pt]

& 24
& \sigest{$-0.060$}{($-0.091$, $-0.030$)}
& \est{$-0.145$}{($-1.760$, $1.423$)}
& & 24
& \est{$-0.009$}{($-0.110$, $0.086$)}
& \est{$0.086$}{($-1.302$, $1.664$)} \\
\addlinespace[2pt]

& 36
& \sigest{$-0.078$}{($-0.119$, $-0.039$)}
& \est{$-0.238$}{($-2.027$, $1.407$)}
& & 36
& \est{$-0.012$}{($-0.140$, $0.117$)}
& \est{$-1.004$}{($-2.827$, $0.523$)} \\
\addlinespace[2pt]

& 48
& \sigest{$-0.077$}{($-0.117$, $-0.038$)}
& \est{$-0.306$}{($-2.233$, $1.690$)}
& & 48
& \est{$-0.011$}{($-0.136$, $0.114$)}
& \est{$-1.498$}{($-4.023$, $1.068$)} \\

\addlinespace[6pt]

Diabetes & 0
& \est{$0.004$}{($-0.017$, $0.031$)}
& \est{$-0.077$}{($-1.850$, $1.617$)}
& Walk steps (1) & 0
& \est{$-0.019$}{($-0.060$, $0.012$)}
& \est{$-0.439$}{($-1.874$, $0.998$)} \\
\addlinespace[2pt]

& 12
& \est{$-0.004$}{($-0.021$, $0.015$)}
& \est{$-0.278$}{($-2.386$, $1.626$)}
& & 12
& \est{$0.016$}{($-0.010$, $0.040$)}
& \est{$0.053$}{($-1.644$, $1.712$)} \\
\addlinespace[2pt]

& 24
& \est{$-0.008$}{($-0.051$, $0.031$)}
& \est{$0.176$}{($-1.345$, $1.672$)}
& & 24
& \est{$0.037$}{($-0.020$, $0.093$)}
& \est{$0.053$}{($-1.269$, $1.382$)} \\
\addlinespace[2pt]

& 36
& \est{$-0.011$}{($-0.065$, $0.042$)}
& \est{$0.306$}{($-1.345$, $1.955$)}
& & 36
& \est{$0.048$}{($-0.025$, $0.124$)}
& \est{$0.476$}{($-0.986$, $2.024$)} \\
\addlinespace[2pt]

& 48
& \est{$-0.011$}{($-0.064$, $0.040$)}
& \est{$0.245$}{($-0.724$, $1.172$)}
& & 48
& \est{$0.047$}{($-0.024$, $0.121$)}
& \est{$1.206$}{($-1.053$, $3.398$)} \\

\addlinespace[6pt]

KL & 0
& \sigest{$0.031$}{($0.004$, $0.062$)}
& \est{$0.949$}{($-0.709$, $2.719$)}
& Walk steps (2) & 0
& \est{$-0.011$}{($-0.048$, $0.021$)}
& \est{$0.527$}{($-0.765$, $1.963$)} \\
\addlinespace[2pt]

& 12
& \sigest{$-0.026$}{($-0.040$, $-0.013$)}
& \est{$0.119$}{($-1.955$, $2.189$)}
& & 12
& \est{$0.009$}{($-0.015$, $0.035$)}
& \est{$-0.484$}{($-2.123$, $1.068$)} \\
\addlinespace[2pt]

& 24
& \sigest{$-0.061$}{($-0.085$, $-0.036$)}
& \est{$-0.531$}{($-2.245$, $0.957$)}
& & 24
& \est{$0.020$}{($-0.037$, $0.077$)}
& \est{$-0.193$}{($-1.488$, $1.130$)} \\
\addlinespace[2pt]

& 36
& \sigest{$-0.079$}{($-0.112$, $-0.047$)}
& \est{$-0.713$}{($-2.407$, $0.959$)}
& & 36
& \est{$0.027$}{($-0.048$, $0.100$)}
& \est{$0.192$}{($-1.277$, $1.645$)} \\
\addlinespace[2pt]

& 48
& \sigest{$-0.078$}{($-0.110$, $-0.045$)}
& \sigest{$-2.377$}{($-3.762$, $-0.961$)}
& & 48
& \est{$0.026$}{($-0.045$, $0.099$)}
& \est{$-0.539$}{($-2.534$, $1.443$)} \\

\addlinespace[6pt]

Medication & 0
& \sigest{$0.989$}{($0.169$, $1.812$)}
& \est{$0.486$}{($-0.331$, $1.229$)}
& Walk time (1) & 0
& \est{$-0.039$}{($-0.095$, $0.005$)}
& \est{$0.725$}{($-0.319$, $1.890$)} \\
\addlinespace[2pt]

& 12
& \sigest{$-0.824$}{($-1.143$, $-0.503$)}
& \est{$0.816$}{($-0.192$, $1.774$)}
& & 12
& \est{$0.032$}{($-0.000$, $0.066$)}
& \est{$-0.507$}{($-2.216$, $1.088$)} \\
\addlinespace[2pt]

& 24
& \sigest{$-1.923$}{($-2.254$, $-1.602$)}
& \est{$-0.241$}{($-1.174$, $0.712$)}
& & 24
& \sigest{$0.075$}{($0.001$, $0.146$)}
& \est{$-0.526$}{($-1.972$, $0.644$)} \\
\addlinespace[2pt]

& 36
& \sigest{$-2.507$}{($-2.991$, $-2.053$)}
& \sigest{$-1.449$}{($-2.370$, $-0.515$)}
& & 36
& \sigest{$0.097$}{($0.001$, $0.193$)}
& \est{$0.434$}{($-1.162$, $2.012$)} \\
\addlinespace[2pt]

& 48
& \sigest{$-2.459$}{($-2.933$, $-2.007$)}
& \sigest{$-2.856$}{($-3.831$, $-1.886$)}
& & 48
& \sigest{$0.095$}{($0.002$, $0.188$)}
& \est{$-0.368$}{($-2.714$, $1.961$)} \\

\addlinespace[6pt]

Weight & 0
& \sigest{$0.026$}{($0.001$, $0.052$)}
& \est{$0.112$}{($-1.811$, $2.017$)}
& Walk time (2) & 0
& \sigest{$-0.078$}{($-0.164$, $-0.006$)}
& \est{$0.178$}{($-1.185$, $1.624$)} \\
\addlinespace[2pt]

& 12
& \sigest{$-0.022$}{($-0.036$, $-0.008$)}
& \est{$-0.018$}{($-2.257$, $2.194$)}
& & 12
& \sigest{$0.065$}{($0.024$, $0.109$)}
& \est{$0.291$}{($-1.248$, $1.937$)} \\
\addlinespace[2pt]

& 24
& \sigest{$-0.050$}{($-0.079$, $-0.024$)}
& \est{$-0.032$}{($-1.747$, $1.666$)}
& & 24
& \sigest{$0.151$}{($0.070$, $0.240$)}
& \est{$0.036$}{($-1.184$, $1.404$)} \\
\addlinespace[2pt]

& 36
& \sigest{$-0.066$}{($-0.101$, $-0.029$)}
& \est{$-0.040$}{($-1.966$, $1.769$)}
& & 36
& \sigest{$0.197$}{($0.084$, $0.309$)}
& \est{$-0.658$}{($-1.585$, $0.236$)} \\
\addlinespace[2pt]

& 48
& \sigest{$-0.064$}{($-0.099$, $-0.028$)}
& \est{$0.050$}{($-2.200$, $2.241$)}
& & 48
& \sigest{$0.194$}{($0.081$, $0.302$)}
& \est{$-0.814$}{($-2.534$, $0.950$)} \\

\addlinespace[6pt]

Systolic BP & 0
& \est{$0.032$}{($-0.071$, $0.142$)}
& \est{$-0.568$}{($-1.498$, $0.367$)}
& CESD & 0
& \sigest{$0.137$}{($0.011$, $0.276$)}
& \est{$-0.200$}{($-1.252$, $0.772$)} \\
\addlinespace[2pt]

& 12
& \est{$-0.026$}{($-0.105$, $0.051$)}
& \est{$0.717$}{($-0.335$, $1.845$)}
& & 12
& \sigest{$-0.114$}{($-0.188$, $-0.046$)}
& \est{$0.262$}{($-0.858$, $1.431$)} \\
\addlinespace[2pt]

& 24
& \est{$-0.061$}{($-0.233$, $0.117$)}
& \est{$0.038$}{($-0.965$, $0.926$)}
& & 24
& \sigest{$-0.267$}{($-0.399$, $-0.135$)}
& \est{$-0.188$}{($-1.301$, $0.779$)} \\
\addlinespace[2pt]

& 36
& \est{$-0.079$}{($-0.307$, $0.152$)}
& \est{$-0.081$}{($-1.046$, $0.903$)}
& & 36
& \sigest{$-0.348$}{($-0.533$, $-0.182$)}
& \est{$0.434$}{($-0.644$, $1.581$)} \\
\addlinespace[2pt]

& 48
& \est{$-0.078$}{($-0.285$, $0.165$)}
& \est{$0.619$}{($-0.423$, $1.645$)}
& & 48
& \sigest{$-0.341$}{($-0.520$, $-0.178$)}
& \est{$0.453$}{($-0.778$, $1.643$)} \\

\addlinespace[6pt]

Diastolic BP & 0
& \est{$0.029$}{($-0.080$, $0.152$)}
& \est{$0.622$}{($-0.216$, $1.534$)}
& PCS & 0
& \sigest{$-0.253$}{($-0.490$, $-0.031$)}
& \sigest{$-2.335$}{($-3.660$, $-0.987$)} \\
\addlinespace[2pt]

& 12
& \est{$-0.024$}{($-0.110$, $0.061$)}
& \est{$-0.355$}{($-1.440$, $0.654$)}
& & 12
& \sigest{$0.210$}{($0.106$, $0.319$)}
& \est{$0.514$}{($-0.747$, $1.874$)} \\
\addlinespace[2pt]

& 24
& \est{$-0.056$}{($-0.243$, $0.141$)}
& \est{$-0.586$}{($-1.561$, $0.225$)}
& & 24
& \sigest{$0.491$}{($0.300$, $0.672$)}
& \est{$1.077$}{($-0.204$, $2.284$)} \\
\addlinespace[2pt]

& 36
& \est{$-0.073$}{($-0.314$, $0.184$)}
& \est{$0.197$}{($-0.653$, $1.189$)}
& & 36
& \sigest{$0.640$}{($0.393$, $0.893$)}
& \est{$1.198$}{($-0.022$, $2.405$)} \\
\addlinespace[2pt]

& 48
& \est{$-0.072$}{($-0.301$, $0.189$)}
& \est{$-0.692$}{($-1.783$, $0.339$)}
& & 48
& \sigest{$0.628$}{($0.381$, $0.874$)}
& \sigest{$4.915$}{($3.711$, $6.146$)} \\

\addlinespace[6pt]

20m walk pace & 0
& \est{$0.040$}{($-0.003$, $0.094$)}
& \est{$0.384$}{($-1.323$, $2.097$)}
& MCS & 0
& \est{$0.007$}{($-0.100$, $0.108$)}
& \sigest{$-1.218$}{($-2.329$, $-0.205$)} \\
\addlinespace[2pt]

& 12
& \sigest{$-0.033$}{($-0.066$, $-0.004$)}
& \est{$-0.132$}{($-2.115$, $1.724$)}
& & 12
& \est{$-0.005$}{($-0.078$, $0.072$)}
& \est{$0.321$}{($-0.879$, $1.484$)} \\
\addlinespace[2pt]

& 24
& \sigest{$-0.076$}{($-0.142$, $-0.008$)}
& \est{$-0.155$}{($-1.766$, $1.260$)}
& & 24
& \est{$-0.012$}{($-0.186$, $0.162$)}
& \est{$0.745$}{($-0.262$, $1.870$)} \\
\addlinespace[2pt]

& 36
& \sigest{$-0.100$}{($-0.187$, $-0.011$)}
& \est{$-0.254$}{($-1.974$, $1.435$)}
& & 36
& \est{$-0.016$}{($-0.239$, $0.216$)}
& \est{$0.168$}{($-0.920$, $1.272$)} \\
\addlinespace[2pt]

& 48
& \sigest{$-0.098$}{($-0.183$, $-0.011$)}
& \est{$-0.499$}{($-3.158$, $2.078$)}
& & 48
& \est{$-0.016$}{($-0.231$, $0.217$)}
& \sigest{$1.865$}{($0.614$, $3.124$)} \\

\addlinespace[6pt]

Chair pace & 0
& \est{$-0.007$}{($-0.066$, $0.052$)}
& \est{$-0.400$}{($-1.784$, $0.902$)}
& PASE & 0
& \est{$0.028$}{($-0.055$, $0.121$)}
& \est{$-0.681$}{($-1.567$, $0.158$)} \\
\addlinespace[2pt]

& 12
& \est{$0.005$}{($-0.037$, $0.047$)}
& \est{$0.433$}{($-1.093$, $2.003$)}
& & 12
& \est{$-0.023$}{($-0.084$, $0.045$)}
& \est{$1.025$}{($-0.048$, $2.126$)} \\
\addlinespace[2pt]

& 24
& \est{$0.013$}{($-0.079$, $0.112$)}
& \est{$0.341$}{($-0.863$, $1.712$)}
& & 24
& \est{$-0.053$}{($-0.193$, $0.098$)}
& \est{$0.348$}{($-0.552$, $1.262$)} \\
\addlinespace[2pt]

& 36
& \est{$0.017$}{($-0.108$, $0.142$)}
& \est{$-0.339$}{($-1.825$, $0.994$)}
& & 36
& \est{$-0.069$}{($-0.261$, $0.119$)}
& \est{$-0.702$}{($-1.680$, $0.239$)} \\
\addlinespace[2pt]

& 48
& \est{$0.017$}{($-0.101$, $0.144$)}
& \est{$0.002$}{($-1.935$, $1.837$)}
& & 48
& \est{$-0.068$}{($-0.253$, $0.120$)}
& \est{$0.109$}{($-0.916$, $1.088$)} \\

\end{longtable}
}

\begin{table}[htbp]
\centering
\small
\setlength{\tabcolsep}{8pt}
\renewcommand{\arraystretch}{1.15}
\caption{Posterior means and 95\% HPD intervals for the intercept and additional covariates, and error variance under BSTREM with
$(u_1,u_2)=(2,1)$ and CP regression with rank 3 (CP3).}
\label{table:additional_parameters}
\begin{tabular}{@{}lcc@{}}
\toprule
Parameter & BSTREM & CP3 \\
\midrule
Intercept
& 37.46 (33.09, 41.81)
& 42.75 (38.24, 47.22) \\

Sex (female vs.\ male)
& $-0.44$ ($-2.46$, 1.62)
& $-1.33$ ($-3.99$, 1.37) \\

Baseline KOOS
& 0.552 (0.501, 0.603)
& 0.493 (0.442, 0.546) \\

$\sigma^2$
& 247.6 (226.2, 269.3)
& 208.5 (191.0, 226.7) \\

\bottomrule
\end{tabular}
\end{table}

\end{document}